%% file: main.tex
\pdfoutput=1
\documentclass[11pt,letterpaper]{article}
\usepackage{graphicx}
\usepackage[final]{auxlib}
\usepackage{microtype}
\usepackage{needspace}
\usepackage{flafter}
\allowdisplaybreaks[1]
\makeatletter
\renewcommand{\theHALG@line}{\thealgorithm.\arabic{ALG@line}}
\makeatother

\crefname{appendix}{Appendix}{Appendices}
\Crefname{appendix}{Appendix}{Appendices}

\newcommand{\Prob}{\Pr}
\newcommand{\Var}{\mathrm{Var}}
\newcommand{\Unif}{\mathrm{Unif}}
\newcommand{\conv}{\mathrm{conv}}
\newcommand{\eps}{\varepsilon}
\newcommand{\phat}{\widehat{\mathbf{p}}}
\newcommand{\ystar}{\mathbf{y}^{\star}}

\title{Submodular Maximization with Comparison Oracle:\\ Continuous Greedy without Values}
\author{%
  Yixiong Gao$^{\dagger}$, Zongqi Wan$^{\ddagger}$, and Ruilong Zhang$^{\S}$\\[0.65em]
  {\normalsize $^{\dagger}$\,Department of Computer Science, City University of Hong Kong}\\
  {\normalsize $^{\ddagger}$\,School of Computing and Information Technology, Great Bay University}\\
  {\normalsize $^{\S}$\,Department of Computer Science, City University of Hong Kong (Dongguan)}\\
  {\small
    \href{mailto:yixiong.gao@my.cityu.edu.hk}{\color{black}\texttt{yixiong.gao@my.cityu.edu.hk}},
    \href{mailto:zqwan@gbu.edu.cn}{\color{black}\texttt{zqwan@gbu.edu.cn}},
    \href{mailto:ruilong.zhang@cityu-dg.edu.cn}{\color{black}\texttt{ruilong.zhang@cityu-dg.edu.cn}}}%
}
\date{}

\begin{document}

\begingroup
\renewcommand{\arraystretch}{1}
\maketitle
\endgroup

\begin{abstract}
\input{00-abstract}
\end{abstract}
\clearpage
\setcounter{tocdepth}{2}
\begingroup
\let\contentscref\cref
\renewcommand{\cref}[1]{\contentscref*{#1}}
\tableofcontents
\endgroup
\setcounter{tocdepth}{3}
\clearpage

\input{10-intro}
\input{30-prelim}
\input{20-techniques}
\input{40-fractional}
\input{50-inequality}
\input{60-seeds}
\input{70-rounding}
\input{80-discussion}

\clearpage
\phantomsection
\addcontentsline{toc}{section}{References}
\bibliographystyle{alpha}
\bibliography{main}

\clearpage

\appendix
\crefalias{section}{appendix}
\crefalias{subsection}{appendix}
\input{99-appendix}

\end{document}

%% file: 00-abstract.tex
We study the maximization of a nonnegative monotone submodular function $f\colon 2^E\to\R_{\ge0}$ given only a \emph{comparison oracle} that answers whether $f(S)\le f(T)$ for any two (possibly infeasible) subsets $S,T\subseteq E$.
For every fixed $\eps>0$, we give randomized polynomial-time algorithms achieving an expected $(1-1/e-\eps)$-approximation for a matroid constraint and a constant number of knapsack constraints, matching the value-oracle hardness up to an additive $\eps$.
More generally, suppose we are given an $\alpha$-approximate additive optimization oracle for a down-closed polytope $P\subseteq[0,1]^E$ containing the incidence vectors of all feasible sets.
Our algorithm produces a polynomial-size list of points in $P$ such that, with high probability, the multilinear extension of $f$ at some point in the list is at least $(1-e^{-\alpha}-\eps)$ times the \emph{integral} optimum.
To obtain an integral solution, we simply round each point in the list using a variant of classical contention resolution or swap rounding, and then compare the resulting feasible sets.

Our algorithm builds on the observation that although continuous greedy estimates the expected marginal gain of each element, its analysis compares only two sums of these gains: one for the chosen direction and one for an optimal solution.
To replicate this comparison without numerical values, we use \emph{self-generated thresholds} produced by $f$ itself.
Sampling two sets $S$ and $R$ over a common random background, we score each small block $T$ by how often $f(S)\le f(R)<f(S\cup T)$, use these scores to update how frequently each block is probed, and simultaneously maintain element prices that steer the additive oracle toward feasible directions.
We establish an \emph{aggregate comparison inequality} showing that these directions close a sufficiently large fraction of the optimality gap \emph{on average} to recover the classical approximation ratio.

%% file: 10-intro.tex
\section{Introduction}
\label{sec:intro}

Maximizing a nonnegative monotone submodular function $f\colon 2^E\to\R_{\ge0}$ subject to combinatorial constraints is a cornerstone of combinatorial optimization, capturing diminishing returns across welfare maximization, data summarization, sensor placement, and preference modeling.
Nearly the entire algorithmic theory of the problem assumes a {\em value oracle} that returns the exact real number $f(S)$ for any queried subset $S\subseteq E$.
In applications driven by human judgments or latent utilities, however, assigning calibrated numerical scores to candidate sets is often far harder than simply judging which of two candidates is preferred.
This motivates studying the problem under an arbitrary-set {\em comparison oracle} that, given any two (possibly infeasible) subsets $S,T\subseteq E$, reports only whether $f(S)\le f(T)$, where reversing the query detects ties (see also recent comparison-based work on linear optimization~\cite{CdG+26} and submodular minimization~\cite{FW26}).

Under a cardinality constraint, comparing $S\cup\{e\}$ with $S\cup\{j\}$ directly orders the marginal gains of $e$ and $j$ at a fixed set $S$, so the classical greedy algorithm of Nemhauser, Wolsey, and Fisher~\cite{NWF78} is purely ordinal and immediately retains its optimal $(1-1/e)$-approximation~\cite{NW78,Von13}.
Beyond cardinality, however, purely combinatorial ordinal methods fall short.
Under a matroid constraint, greedy stalls at a $1/2$-approximation~\cite{FNW78}, and although one can push slightly past $1/2$ using only comparisons to obtain a $0.5008$-approximation by adapting the combinatorial algorithm of Buchbinder, Feldman, and Garg~\cite{BFG19},\footnote{In our initial attempts, we further pushed this combinatorial comparison-oracle route up to $0.5311$ by building on~\cite{BFG19,BF24det} (see \Cref{sec:discussion}).} this combinatorial route stops well short of $1-1/e$.
Even for a single knapsack constraint, classical density greedy~\cite{Svi04} compares marginal gains per unit size, ratios that pairwise set comparisons cannot generally order.
In the value-oracle model, the unifying breakthrough across matroids, knapsacks, and general constraints was the relax-and-round paradigm on the multilinear extension $F$: first compute a fractional point $\bx$ in a down-closed polytope $P$ via continuous greedy~\cite{Von08,CCPV11}, and then round $\bx$ to a feasible set.
Crucially, many modern rounding procedures, including swap rounding for matroids~\cite{CVZ10} and monotone contention resolution schemes for knapsacks and constraint intersections~\cite{CVZ14}, are completely objective-independent and require no access to $f$ at all.
The core challenge in bringing this entire framework to the comparison model therefore lies squarely in the fractional optimization step:
\begin{quote}
\itshape
Given only a comparison oracle for $f$ and linear optimization over an arbitrary down-closed polytope $P$, can we compute a fractional solution $\bx\in P$ whose multilinear value $F(\bx)$ is at least $(1-1/e-\eps)$ times the optimal integral value?
\end{quote}

The central obstacle is that continuous greedy relies on {\em expected} marginal gains with respect to a random set.
Even if we know the exact ordering of all sets under $f$, comparisons cannot in general determine which of two elements has the larger expected marginal gain.

To illustrate this, let $E=\{a,b,c\}$ and consider the weighted coverage function
\[
    f(S):=\1\{S\cap\{a,c\}\ne\emptyset\}+\theta\,\1\{b\in S\},
    \qquad 0<\theta<1.
\]
Because $0<\theta<1<1+\theta$, every comparison query returns the exact same answer for all $\theta\in(0,1)$.
Now let $B$ be $\emptyset$ or $\{c\}$ with equal probability.
The marginal gain of $a$ is $1$ in the first case and $0$ in the second, whereas the marginal gain of $b$ is always $\theta$.
Their expected marginal gains are therefore $1/2$ and $\theta$, whose relative order cannot be inferred from comparisons.

\paragraph{Continuous greedy without values.}
Despite this obstacle, we answer the question in the affirmative.
For every fixed $\eps>0$, we give a randomized polynomial-time comparison algorithm that computes a fractional solution $\bx\in P$ achieving multilinear value at least $(1-1/e-\eps)$ times the integral optimum whenever $P$ admits exact linear optimization.
More generally, given only an $\alpha$-approximate additive oracle for $P$, our algorithm outputs a polynomial-size list of fractional points matching the classical $(1-e^{-\alpha}-\eps)$ continuous greedy guarantee.
Pairing these fractional solutions with objective-independent rounding immediately yields randomized $(1-1/e-\eps)$-approximations for matroid constraints and any constant number of knapsack constraints, as well as general contention-resolution guarantees across constraint intersections.

Our starting point is a simple observation: although continuous greedy estimates individual expected marginal gains, its analysis compares only two aggregate sums, namely the total gain along the algorithm's chosen direction and that of an optimal solution.
Rather than estimating individual gains, we seek to compare these two sums directly.

Our key idea is {\em self-generated thresholds}: we let $f$ itself generate random thresholds.
Starting from two copies of a common random background set, we independently add random subsets according to a vector called the {\em probe} to form a source set $S$ and a reference set $R$.
We score each element $e$ by how often $f(S)\le f(R)<f(S\cup\{e\})$: intuitively, a larger marginal gain at $S$ widens the range of reference values $f(R)$ that adding $e$ strictly crosses.
Probing individual elements loses a constant factor in this comparison bound, which we recover by probing small sets (blocks) of elements together.

A second difficulty is that these scores depend on the probe that generated them, so a feasible direction with a higher score can still have a smaller expected marginal gain.
We overcome this by maintaining a nonnegative {\em price} for each element alongside the probe: we use the comparison scores to update the probe and feed the element prices to the additive oracle to choose feasible directions.
Whenever the probe demands more of an element than the chosen direction supplies, its price rises, simultaneously discouraging the probe from using that element and increasing its weight in the next oracle call.
We show that, {\em on average} across the trajectory, the chosen directions close a sufficiently large fraction of the optimality gap to recover the classical approximation ratio.

\Needspace{10\baselineskip}
\subsection{Our Results}
\label{sec:main-results}

Let $E$ be a finite ground set of size $n$ and $\cI\subseteq 2^E$ be a nonempty down-closed family of feasible sets.
For $S,T\subseteq E$, let $f(T\mid S):=f(S\cup T)-f(S)$ and write $f(e\mid S)$ for $f(\{e\}\mid S)$.
Recall that $f$ is monotone and submodular if $f(S)\le f(T)$ and $f(U\mid S)\ge f(U\mid T)$ for all $S\subseteq T\subseteq E$ and $U\subseteq E$.
Throughout, let $O\in\cI$ denote an optimal feasible set and $V:=f(O)$.

Our main result matches the optimal value-oracle guarantee for matroid constraints using only comparisons.

\begin{theorem}[Matroid Guarantee]
\label{thm:matroid}
Let $\cI$ be the family of independent sets of a matroid on $E$.
For every fixed $\eps>0$, there is a randomized polynomial-time algorithm using only a matroid independence oracle and arbitrary-set comparisons of $f$ that returns an independent set $I\in\cI$ satisfying
\[
    \E[f(I)]\ge\Bigl(1-\frac1e-\eps\Bigr)V.
\]
\end{theorem}

\paragraph{A fractional guarantee for general constraints.}
To prove \Cref{thm:matroid} and handle general constraints, we first develop a comparison-based fractional algorithm.
For $\bx\in[0,1]^E$, let $R_{\bx}\subseteq E$ include each $e\in E$ independently with probability $x_e$, and define the {\em multilinear extension} of $f$ by $F(\bx):=\E[f(R_{\bx})]$.
Although we cannot evaluate $F(\bx)$ numerically, we can still sample from $R_{\bx}$ and compare realizations.

Let $P\subseteq[0,1]^E$ be a down-closed rational polytope containing $\1_I$ for every $I\in\cI$, accessed through a single global {\em $\alpha$-approximate additive optimization oracle}.
Given any nonnegative rational weight vector $\blambda$, the oracle returns a rational point $\bv\in P$ satisfying
\begin{equation}
    \blambda\cdot\bv\ge\alpha\max_{\bz\in P}\blambda\cdot\bz,
    \label{eq:additive-oracle}
\end{equation}
where $\alpha\in(0,1]$ is a known rational number.
We assume that the oracle runs in time polynomial in $n$, the encoding length of the constraint instance, and the bit length of $\blambda$.

\begin{theorem}[Fractional Continuous Greedy Guarantee]
\label{thm:fractional}
For every fixed $\eps>0$ and every $\delta\in(0,1)$, there is a randomized algorithm using only arbitrary-set comparisons of $f$ and the additive oracle~\eqref{eq:additive-oracle} that returns a polynomial-size list $\cX\subseteq P$ satisfying
\[
    \Prob\!\left[\max_{\bx\in\cX}F(\bx)\ge
    \bigl(1-e^{-\alpha}-\eps\bigr)V\right]\ge1-\delta.
\]
When $\alpha=1$, the algorithm can further return a {\em single} point $\bx\in P$ satisfying
$F(\bx)\ge(1-1/e-\eps)V$ with probability at least $1-\delta$.
Both algorithms run in polynomial time for fixed $\eps$, with polynomial dependence on $\log(1/\delta)$.
\end{theorem}

The list arises from partial enumeration~\cite{Svi04} to handle elements of large value: we guess a short prefix of a greedy ordering of $O$, called the {\em seed}, together with the next element, if any.
For the correct guess, either the seed already captures almost all of $V$, or every remaining element has small marginal gain relative to the seed.
The difficulty is that a single global $\alpha$-approximate additive oracle on $P$ does not in general allow us to optimize over the contracted face fixing the guessed seed to $1$, and for scaled polytopes $bP$ with $b<1$ no point satisfies $x_e=1$ on a nonempty seed.
We avoid contraction by adding a fixed demand for each seed element directly into the price update, so every guess uses the same global oracle on $P$ without requiring contraction or membership oracles, and deterministically outputs a feasible point (\Cref{sec:seed-trials}).

When $\alpha=1$ and the trial for the correct guess succeeds, a fresh sample from its terminal point contains the entire seed with probability $1-O(\eps)$.
Combined with concentration of the residual value, this allows us to select a single point purely by comparing lower empirical quantiles (\Cref{sec:quantile}).
Because our algorithm enumerates both blocks and seeds, the exponent in its running time depends on $1/\eps$, and achieving polynomial dependence on both $n$ and $1/\eps$ remains an interesting open problem.

Notice that \Cref{thm:fractional} benchmarks $F(\bx)$ against the {\em integral} optimum $V$.
With a value oracle, continuous greedy also competes with the fractional optimum $\max_{\bz\in P}F(\bz)$~\cite{Von08,CCPV11,CVZ14}.
In \Cref{prop:frac-obstruction}, however, we show that even for additive functions on two elements with $\alpha=1$, no comparison algorithm returning a single point can guarantee more than $3/5$ of the fractional optimum in expectation, regardless of the number of comparisons.

\paragraph{Rounding the fractional solutions.}
To obtain an integral solution, we round every candidate in the list independently and select the best resulting feasible set by direct comparisons, without ever needing to identify which fractional point has the largest multilinear value.
Suppose we have a polynomial-time rounding procedure that, given a rational point $\bx\in bP$ ($0<b\le1$), returns a feasible set $I_{\bx}\in\cI$ satisfying $\E[f(I_{\bx})]\ge cF(\bx)$ using the given constraint access, any convex decomposition of $\bx$ produced by our algorithm, and comparisons of $f$ (\Cref{sec:prelim-rounding}).
Multiplying each direction returned by the additive oracle by $b$ inside continuous greedy produces points in $bP$ while placing $b$ in the exponent rather than as an outside factor.

\begin{theorem}[General Rounding Guarantee]
\label{thm:rounding}
Let $0<b\le1$ be rational and $0\le c\le1$.
Given the oracles of \Cref{thm:fractional} and a polynomial-time rounding procedure on $bP$ with factor $c$, for every fixed $\eps>0$ there is a randomized polynomial-time algorithm returning a feasible set $I\in\cI$ satisfying
\[
    \E[f(I)]\ge\bigl[c(1-e^{-b\alpha})-\eps\bigr]V.
\]
\end{theorem}

For a matroid constraint, letting $P$ be the matroid independence polytope, the greedy algorithm~\cite{Edm71} computes a maximum-weight basis for any nonnegative prices ($\alpha=1$).
Every candidate in our list is thus an explicit average of basis incidence vectors, and applying swap rounding~\cite{CVZ10} yields $b=c=1$ with no further comparisons during merges, proving \Cref{thm:matroid}.

For more general constraints, we invoke the monotone contention resolution schemes of Chekuri, Vondr\'ak, and Zenklusen~\cite{CVZ14}.
Such a scheme samples $R_{\bx}$ and discards elements to restore feasibility: if every sampled element survives with conditional probability at least $c$, monotonicity ensures that the expected value of the rounded set is at least $cF(\bx)$ (\Cref{prop:cvz}).
Furthermore, for an intersection of constraints, running the individual schemes on the same sample $R_{\bx}$ with independent internal randomness and taking the intersection of their outputs preserves monotonicity and multiplies their balance factors.

\begin{corollary}[Comparison-Oracle Contention Resolution and Composition]
\label{cor:crs}
Let $0<b\le1$ be rational and $c,c_1,\ldots,c_\ell\in[0,1]$.
Given arbitrary-set comparisons of $f$ and the additive oracle~\eqref{eq:additive-oracle} for $P$, we have the following guarantees for every fixed $\eps>0$.
\begin{enumerate}[label=(\alph*),leftmargin=2em,itemsep=3pt,topsep=3pt]
  \item If $(P,\cI)$ admits an efficiently implementable, objective-independent monotone $(b,c)$-balanced contention resolution scheme (CRS), then a randomized polynomial-time algorithm returns $I\in\cI$ with $\E[f(I)]\ge[c(1-e^{-b\alpha})-\eps]V$.
  \item Let $P=\bigcap_{j=1}^{\ell}P_j$ and $\cI=\bigcap_{j=1}^{\ell}\cI_j$, where each $\cI_j$ is down-closed.
  If each $(P_j,\cI_j)$ admits an efficiently implementable, objective-independent monotone $(b,c_j)$-balanced CRS, then a randomized polynomial-time algorithm returns $I\in\cI$ with
  \[
      \E[f(I)]\ge\Bigl[(1-e^{-b\alpha})\prod_{j=1}^{\ell}c_j-\eps\Bigr]V.
  \]
\end{enumerate}
\end{corollary}

\paragraph{Knapsack constraints.}
For a constant number of knapsack constraints, we would like to take both $b$ and $c$ close to $1$ in \Cref{cor:crs}(a).
Because the item sizes are given explicitly, we follow Kulik, Shachnai, and Tamir~\cite{KST13} and Chekuri, Vondr\'ak, and Zenklusen~\cite{CVZ14} by enumerating a small feasible set and reserving the capacity it occupies in each knapsack.
For the correct guess, discarding items that are large relative to any remaining budget loses only a small fraction of $V$, and applying \Cref{cor:crs}(a) to the remaining small items recovers the tight $(1-1/e-\eps)$-approximation.

\begin{corollary}[Knapsack Constraints]
\label{cor:apps}
For every fixed integer $\ell\ge1$ and every fixed $\eps>0$, there is a randomized polynomial-time algorithm for the intersection of $\ell$ knapsack constraints that uses only arbitrary-set comparisons of $f$ and the explicitly given nonnegative rational item sizes and budgets, and returns a feasible set $I\in\cI$ satisfying
\[
    \E[f(I)]\ge\Bigl(1-\frac1e-\eps\Bigr)V.
\]
\end{corollary}

\begin{remark}[Intersections of Matroids, Knapsacks, and Matchings]
For any constant number of matroid constraints, knapsack constraints, and matching constraints in simple graphs, one can choose a common constant $b>0$ yielding a constant balance factor for each constraint.
Since linear optimization over the intersection of their relaxations can be solved in polynomial time via separation~\cite{Edm65,PR82,GLS93}, \Cref{cor:crs}(b) yields a constant-factor comparison-oracle approximation (\Cref{prop:intersections}).
\end{remark}

\subsection{Related Work}
\label{sec:related}

\paragraph{Optimization using comparisons.}
Learning to compare sets from pairwise comparisons, including for submodular valuations, was studied in a PAC framework by Balcan, Vitercik, and White~\cite{BVW16}, while Singla, Tschiatschek, and Krause~\cite{STK16} studied cardinality-constrained submodular maximization under noisy comparisons of marginal gains at a common set.

Closer to our setting, Cohen-Addad et al.~\cite{CdG+26} initiated the study of combinatorial optimization with an unknown additive objective under exact comparisons between {\em feasible} sets.
They showed that $\widetilde O(n^2)$ comparisons suffice information-theoretically for any set system on $n$ elements and gave polynomial-time algorithms for several fundamental problems, including minimum-weight matroid bases and bipartite matchings.
In our problem, the unknown objective is submodular and we allow comparisons between arbitrary sets, while the linear weights passed to~\eqref{eq:additive-oracle} are chosen by the algorithm even though the marginal gains of $f$ are unknown.

For submodular minimization, Fox and Woodruff~\cite{FW26} recently gave a deterministic polynomial-time algorithm that finds a nontrivial minimizer of a symmetric submodular function using $O(n^3)$ comparisons, matching the best known deterministic value-oracle bound and yielding a comparison-only algorithm for weighted minimum cut.

\paragraph{Monotone submodular maximization with a value oracle.}
For a cardinality constraint, the $(1-1/e)$-approximation of Nemhauser, Wolsey, and Fisher~\cite{NWF78} is optimal in the value-oracle model~\cite{NW78,Von13} and NP-hard to improve even for maximum coverage~\cite{Fei98}.
For matroid constraints, the greedy algorithm of Fisher, Nemhauser, and Wolsey~\cite{FNW78} achieves a $1/2$-approximation, and Buchbinder, Feldman, and Garg~\cite{BFG19} gave a deterministic combinatorial $0.5008$-approximation. Our own initial attempts in the comparison model built on their approach (\Cref{sec:discussion}).

Vondr\'ak~\cite{Von08} introduced the continuous greedy algorithm for submodular welfare maximization, and Calinescu, Chekuri, P\'al, and Vondr\'ak~\cite{CCPV11} combined it with pipage rounding to achieve the optimal $(1-1/e)$-approximation for matroid constraints.
Alternative optimal value-oracle frameworks include non-oblivious local search~\cite{FW14,BF24det} and a Poisson-process method~\cite{GKS26}.
In non-oblivious local search, even comparing two candidate solutions requires evaluating a weighted sum of function values, whereas in continuous greedy the analogous obstacle is that element weights are expectations over random sets.
Our algorithm resolves this by learning element prices purely from comparisons, after which swap rounding~\cite{CVZ10} produces an independent set with no further access to $f$.

For a single knapsack constraint, Sviridenko~\cite{Svi04} achieved a $(1-1/e)$-approximation via partial enumeration combined with a density-greedy step comparing marginal gains per unit size, ratios that pairwise comparisons at a common set cannot in general order.
For any constant number of knapsacks, Kulik, Shachnai, and Tamir~\cite{KST13} obtained a $(1-1/e-\eps)$-approximation via the multilinear relaxation.
More generally, Chekuri, Vondr\'ak, and Zenklusen~\cite{CVZ14} introduced contention resolution schemes to round fractional solutions under broad constraint classes and their intersections, and Bruggmann and Zenklusen~\cite{BZ22} obtained an optimal monotone contention resolution scheme for bipartite matchings.

\paragraph{Non-monotone submodular maximization.}
For unconstrained maximization of a nonnegative submodular function, Feige, Mirrokni, and Vondr\'ak~\cite{FMV11} gave the first constant-factor approximation together with a value-oracle upper bound of $1/2$, which Buchbinder, Feldman, Naor, and Schwartz~\cite{BFNS15} matched via randomized double greedy, whose inclusion probabilities depend on numerical ratios of marginal gains.

Over solvable down-closed polytopes, Feldman, Naor, and Schwartz~\cite{FNS11} introduced measured continuous greedy, achieving a $(1/e-o(1))$-approximation to the integral optimum.
Under a matroid constraint, this barrier was improved to $0.372-o(1)$ by Ene and Nguyen~\cite{EN16}, and subsequently to $0.385$~\cite{BF19} and $0.401$~\cite{BF24dr} by Buchbinder and Feldman, with Chen, Lin, Sun, and Zhang~\cite{CLSZ26} recently matching the $0.401$ factor deterministically.
In a recent preprint, Aggarwal and Lu~\cite{AL26} obtain a $(4/9-\eps)$-approximation for matroids in an oracle model that additionally provides projections and convex decompositions.

On the hardness side, Oveis Gharan and Vondr\'ak~\cite{OV11} established value-oracle upper bounds of $0.478$ for matroid constraints and $0.491$ for cardinality constraints, and Qi~\cite{Qi22} tightened the cardinality bound to $0.478$.
More recently, Feldman and Kuhnle~\cite{FK26} and Aggarwal and Lu~\cite{AL26} improved the cardinality-constraint upper bound to $8/17$ and approximately $0.47044$, respectively.

\paragraph{Organization.}
We begin in \Cref{sec:prelim} by reviewing the multilinear extension, normalization conventions, and rounding tools used throughout the paper.
\Cref{sec:overview} presents an overview of our techniques, explaining how to extract comparison scores via self-generated thresholds, learn feasible directions, and translate average progress into the classical continuous greedy guarantee.
\Cref{sec:fractional} gives the algorithm and its analysis under the small-singleton assumption, relying on an aggregate comparison inequality proved in \Cref{sec:inequality}.
\Cref{sec:seeds} removes the small-singleton assumption via partial enumeration and completes the proof of \Cref{thm:fractional}.
\Cref{sec:rounding} rounds the resulting fractional lists to establish our integral guarantees, \Cref{sec:discussion} discusses the fractional-optimum barrier, and \Cref{app:impl} details the parameter choices, finite-precision implementation, and running time.

%% file: 30-prelim.tex
\Needspace{10\baselineskip}
\section{Preliminaries}
\label{sec:prelim}

In this section, we collect the notation, multilinear-extension properties, normalization conventions, and rounding tools used throughout the paper.
Recall that the multilinear extension is defined by $F(\bx):=\E[f(R_{\bx})]$, where $R_{\bx}\subseteq E$ includes each element $e\in E$ independently with probability $x_e$.
Even when $\bx\in P$, a random sample $R_{\bx}$ need not be feasible: for example, under a cardinality constraint of $1$ on two elements, $\bx=(1/2,1/2)$ lies in $P$, yet $R_{\bx}$ contains both elements with probability $1/4$.
Because our oracle allows arbitrary-set comparisons, such infeasible samples can still be used when choosing feasible directions, while producing an integral feasible set requires a rounding procedure.

\subsection{Expected Marginal Gains and Feasible Directions}
\label{sec:prelim-directions}

Fix a fractional point $\bx\in P$ and a direction $\bv\in P$.
Whenever $\bx\in tP$ for $0\le t<1$, convexity and down-closedness ensure that $\bx+s\bv\in(t+s)P\subseteq P$ for all $0\le s\le 1-t$.
For each element $e\in E$, define its {\em expected marginal gain} as $u_e(\bx):=\E[f(e\mid R_{\bx})]$.
Because $e$ contributes zero when it is already present in $R_{\bx}$ and $\partial_e F(\bx)=\E[f(e\mid R_{\bx}\setminus\{e\})]$~\cite[Section~2.1]{CCPV11}, we have
\[
    u_e(\bx)=(1-x_e)\partial_e F(\bx)
    \qquad\text{and hence}\qquad
    \bu(\bx)\cdot\bv\le\nabla F(\bx)\cdot\bv.
\]
Thus, $\bu(\bx)\cdot\bv$ lower bounds the instantaneous rate at which $F$ increases along $\bv$.

Recall that $O\in\cI$ is an optimal feasible set with $V=f(O)$.
By submodularity and monotonicity, every set $B\subseteq E$ satisfies
\[
    \sum_{e\in O}f(e\mid B)\ge f(O\mid B)\ge V-f(B).
\]
Taking expectations over $B\sim R_{\bx}$ yields $\bu(\bx)\cdot\1_O\ge V-F(\bx)$.
In \Cref{sec:seeds}, we apply the same inequality to a comparator set that need not be optimal.

Whenever $F(\bx)<V$, we define the vector of {\em normalized marginal gains} by $\bw(\bx):=\bu(\bx)/(V-F(\bx))$.
Then $\bw(\bx)\cdot\1_O\ge 1$, and $\bw(\bx)\cdot\bv$ lower bounds the fraction of the remaining optimality gap closed per unit step along $\bv$.
These vectors are used strictly in the analysis.

For any $\bx\le\bx'$, coupling the product samples via common uniform random variables yields $R_{\bx}\subseteq R_{\bx'}$, so diminishing returns implies $\bu(\bx)\ge\bu(\bx')$.
Moreover, $F$ has zero diagonal second derivatives and nonpositive mixed second derivatives~\cite[Section~2.1]{CCPV11}, which implies that $F$ is concave along every nonnegative direction and convex along every exchange direction $\1_{\{i\}}-\1_{\{j\}}$.

\paragraph{Choosing a feasible direction.}
Given nonnegative rational weights $\blambda$, the additive oracle~\eqref{eq:additive-oracle} returns a direction $\bv\in P$.
Because $\1_O\in P$, this direction satisfies
\begin{equation}
    \blambda\cdot\bv\ge\alpha\,\blambda\cdot\1_O.
    \label{eq:relaxed-oracle}
\end{equation}
Our trajectory analysis depends on the additive oracle only through~\eqref{eq:relaxed-oracle} against the fixed comparator $O$.
Consequently, when we need directions in a scaled polytope $bP$ ($0<b\le 1$), taking $b\bv$ satisfies~\eqref{eq:relaxed-oracle} with $b\alpha$ in place of $\alpha$ using the same global oracle on $P$, without requiring $\1_O\in bP$.

\paragraph{Normalization and conventions.}
We say that $f$ is {\em normalized} if $f(\emptyset)=0$.
Subtracting the constant baseline $f(\emptyset)$ leaves all comparison outcomes, all marginal gains, and the gap $V-F(\bx)$ unchanged.
Moreover, for every $a\in[0,1]$,
\[
    F(\bx)-f(\emptyset)\ge a\bigl(V-f(\emptyset)\bigr)
    \quad\Longrightarrow\quad F(\bx)\ge aV.
\]
If $V=f(\emptyset)$, every feasible solution trivially meets the guarantee, so the algorithm need not test for this degenerate case.
Throughout \Cref{sec:overview,sec:fractional,sec:inequality,sec:seeds}, we therefore assume that $f$ is normalized and $V>0$.

If $n=0$, the algorithms trivially return $\0$ or $\emptyset$.
Without loss of generality, we take $\eps\in(0,1/8]$ to be rational (reducing larger tolerances if necessary), and for a failure probability $\delta\in(0,1)$ we only require the integer $\lceil\log_2(1/\delta)\rceil$ as input (\Cref{app:complexity}).
In the main text we present and analyze our algorithms using exact arithmetic and ideal continuous sampling, deferring the finite-bit implementation and verification to \Cref{app:impl}.

\Needspace{8\baselineskip}
\subsection{Rounding and Contention Resolution}
\label{sec:prelim-rounding}

We restore the original unnormalized baseline $f(\emptyset)$ before rounding.
Returning to the two-element cardinality-$1$ example with $\bx=(1/2,1/2)$, choosing $I_{\bx}$ to be $\{i\}$ or $\{j\}$ uniformly at random yields
\[
    \E[f(I_{\bx})]=\frac{f(\{i\})+f(\{j\})}{2}\ge F(\bx)
\]
by convexity of $F$ along the exchange direction $\1_{\{i\}}-\1_{\{j\}}$.
Swap rounding generalizes this observation to arbitrary matroid constraints (\Cref{sec:rounding-matroid}).

More generally, fix rational $0<b\le 1$ and $0\le c\le 1$.
A {\em polynomial-time rounding procedure on $bP$ with factor $c$} takes a rational point $\bx\in bP$ and outputs a feasible set $I_{\bx}\in\cI$ on every realization such that
\begin{equation}
    \E[f(I_{\bx})]\ge cF(\bx).
    \label{eq:rounding-interface}
\end{equation}
The procedure runs in polynomial time using the given constraint access, any convex decomposition of $\bx$ produced by our algorithm, and comparisons of $f$, and need not preserve guessed seeds.
The expectation in~\eqref{eq:rounding-interface} is taken over the fresh internal randomness of the rounding step with $\bx$ and its decomposition fixed.

\paragraph{Contention resolution.}
A canonical way to round $\bx\in bP$ is to sample $R_{\bx}$ and prune elements to recover feasibility.
Following Chekuri, Vondr\'ak, and Zenklusen~\cite[Definition~1.2]{CVZ14}, a {\em $(b,c)$-balanced contention resolution scheme} (CRS) for $(P,\cI)$ specifies, for each $\bx\in bP$, a randomized map $\pi_{\bx}$ returning a feasible subset of $R\cap\supp(\bx)$ for every $R\subseteq E$, where $\supp(\bx):=\{e\in E:x_e>0\}$.
The balance condition requires every sampled element to survive with conditional probability at least $c$, namely
\[
    \Prob[e\in\pi_{\bx}(R_{\bx})\mid e\in R_{\bx}]\ge c
    \qquad(\forall e\in\supp(\bx)),
\]
where the probability is over both $R_{\bx}$ and the internal randomness of $\pi_{\bx}$.
The scheme is {\em monotone} if $\Prob[e\in\pi_{\bx}(R)]\ge\Prob[e\in\pi_{\bx}(R')]$ for all fixed sets $R\subseteq R'\subseteq E$ and every $e\in R$.

Monotonicity links elementwise survival probabilities to expected submodular value: fixing an ordering of $E$ and considering the marginal gain of each sampled element $e$ over earlier sampled elements, removing other elements from the sample can decrease neither this marginal gain (by submodularity) nor the survival probability of $e$ (by monotonicity).
This yields the following two standard properties.

\begin{proposition}[{\cite[Theorem~1.3 and Lemma~1.6]{CVZ14}}]
\label{prop:cvz}
Let $0<b\le 1$ and $c,c_1,\ldots,c_\ell\in[0,1]$.
\begin{enumerate}[label=(\alph*),leftmargin=2em,itemsep=3pt,topsep=3pt]
  \item If $\pi$ is a monotone $(b,c)$-balanced CRS for $(P,\cI)$, then for every nonnegative monotone submodular function $f$ and every $\bx\in bP$,
  $\E[f(\pi_{\bx}(R_{\bx}))]\ge cF(\bx)$.
  \item Let $P=\bigcap_{j=1}^{\ell}P_j$ and $\cI=\bigcap_{j=1}^{\ell}\cI_j$, where each $\cI_j$ is down-closed.
  If each $(P_j,\cI_j)$ admits a monotone $(b,c_j)$-balanced CRS, then for each $\bx\in bP$, running the $\ell$ schemes on the {\em same} set $R$ with independent internal randomness and taking the intersection of their outputs yields a monotone $(b,\prod_{j=1}^{\ell}c_j)$-balanced CRS for $(P,\cI)$.
\end{enumerate}
\end{proposition}

A scheme is {\em efficiently implementable and objective-independent} if $\pi_{\bx}(R)$ can be computed in polynomial time for any rational $\bx\in bP$ and $R\subseteq E$ without querying $f$.
By \Cref{prop:cvz}(a), any such monotone scheme directly implements~\eqref{eq:rounding-interface} once $R_{\bx}$ is sampled, allowing us to round each point in a candidate list on $bP$ and select the best resulting set via comparisons.

%% file: 20-techniques.tex
\Needspace{12\baselineskip}
\section{Technique Overview}
\label{sec:overview}

We now explain how to construct the candidate list in \Cref{thm:fractional} using only comparisons of $f$.
We begin by recalling how classical continuous greedy~\cite{Von08,CCPV11} chooses feasible directions using value queries (\Cref{sec:overview-recap}).
Although it estimates individual expected marginal gains, its analysis compares only two sums of these gains: one for the chosen direction and one for an optimal solution.
This motivates bounding the two sums directly via comparisons.
We explain how to do so via self-generated thresholds, turning pairwise comparisons into scores first for marginal gains with respect to a fixed set and then for expected marginal gains (\Cref{sec:overview-comparisons}).
Because probing individual elements loses a constant factor, \Cref{sec:overview-blocks} recovers the tight constant by probing small blocks of elements together under the small-singleton assumption, yielding our aggregate comparison inequality.

A central difficulty is that these comparison scores depend on how frequently we probe each block, so a new direction with a higher score may have a smaller marginal gain.
In \Cref{sec:overview-directions}, we cast direction selection as a primal--dual online convex optimization game: nonnegative element prices decouple the block probe from the feasible polytope so that the additive oracle supplies an $\alpha$-approximate feasible direction without projecting onto $P$, allowing us to bound the {\em cumulative} progress along the returned directions.
\Cref{sec:overview-ratio} then explains why an {\em average} progress bound across the trajectory suffices to recover the classical approximation ratio.
Finally, \Cref{sec:overview-roadmap} removes the small-singleton assumption and outlines fractional selection and rounding.

\subsection{Continuous Greedy with a Value Oracle}
\label{sec:overview-recap}

At any fractional point $\bx\in P$, a value oracle lets us estimate each expected marginal gain $u_e(\bx)$ by repeatedly sampling $B\sim R_{\bx}$ and averaging $f(B\cup\{e\})-f(B)$, and continuous greedy passes these estimates as weights to~\eqref{eq:additive-oracle}.
Ignoring sampling and discretization errors, suppose that starting from $\bx(0)=\0$ we move for one unit of time along directions $\bv\in P$ satisfying~\eqref{eq:relaxed-oracle} with weights $\bu(\bx)$.
For every $t\in(0,1]$, $\bx(t)/t$ is an average of feasible directions, so $\bx(t)\in tP\subseteq P$.
Writing $\bx=\bx(t)$ and $\bv=\bx'(t)$, \Cref{sec:prelim-directions} gives
\[
    \frac{d}{dt}F(\bx(t))\ge
    \bu(\bx)\cdot\bv\ge\alpha\,\bu(\bx)\cdot\1_O
    \ge\alpha\bigl(V-F(\bx)\bigr).
\]
Since $F(\0)=0$, integrating yields $V-F(\bx(t))\le e^{-\alpha t}V$, and in particular $F(\bx(1))\ge(1-e^{-\alpha})V$.

\paragraph{The value information we need.}
As illustrated in \Cref{sec:intro}, comparisons may not even reveal which of two expected marginal gains is larger.
Yet the differential inequality above compares only the sums of expected marginal gains along $\bv$ and $\1_O$.
Specifically, suppose $F(\bx)<V$ and write $\bw(\bx):=\bu(\bx)/(V-F(\bx))$ for the normalized marginal gains from \Cref{sec:prelim-directions}.
Given a candidate direction $\by\in P$ with $\bw(\bx)\cdot\by>0$, normalizing all marginal gains by $\bu(\bx)\cdot\by$ yields scores $\bq$ satisfying
\[
    \bq\cdot\by=1
    \qquad\text{and}\qquad
    \bq\cdot\1_O\ge\frac{V-F(\bx)}{\bu(\bx)\cdot\by}=\frac{1}{\bw(\bx)\cdot\by}.
\]
Even if we only have $\bq\cdot\by\le 1$ and the same lower bound on $\bq\cdot\1_O$, the arithmetic--geometric mean inequality $\bw(\bx)\cdot\by+\alpha^2/(\bw(\bx)\cdot\by)\ge 2\alpha$ gives the quantitative tradeoff
\[
    \alpha-\bw(\bx)\cdot\by
    \;\le\;
    \alpha\,\bq\cdot(\alpha\1_O-\by),
\]
which in particular implies $\bw(\bx)\cdot\by\ge\alpha$ whenever $\bq\cdot\by\ge\alpha\bq\cdot\1_O$.
This motivates obtaining analogous upper and lower bounds directly from comparisons, starting with marginal gains relative to a fixed set.

\subsection{Comparison Scores via Self-Generated Thresholds}
\label{sec:overview-comparisons}

Fix a {\em background} set $B\subseteq E$ and a {\em probe} vector $\by\in[0,1]^E$, and define $U_B:=\sum_e y_e f(e\mid B)$.
If $U_B>0$ and the marginal gains were known, assigning each element $e$ the score $q_e:=f(e\mid B)/U_B$ would give, by submodularity,
\[
    \sum_{e\in E}y_eq_e=1
    \qquad\text{and}\qquad
    \sum_{e\in T}q_e\ge\frac{f(T\mid B)}{U_B}
    \quad\text{for every }T\subseteq E.
\]
Our goal is to {\em obtain comparable bounds on these two sums using only comparisons}, without estimating individual coordinates $q_e$.
Indeed, individual scores are unidentifiable: for an additive function on two elements of weights $1$ and $a\in(0,1)$, every comparison outcome is independent of $a$, even though $q_2=a$ when $B=\emptyset$ and $\by=(1,0)$.

\paragraph{Self-generated thresholds.}
Consider first an additive function with weights $a_e$ and $B=\emptyset$.
If we could compare $a_e$ against a uniform threshold drawn from $[0,U_B]$, the event that the threshold falls below $a_e$ would have probability exactly $a_e/U_B$ whenever $a_e\le U_B$.
Because a comparison oracle accepts only subsets of $E$, our first idea is to use self-generated thresholds produced by the objective function itself: draw $s\sim\Unif[0,1]$ and include each element $e$ in a reference set $R$ independently with probability $sy_e$.
Since $\E[f(R)\mid s]=sU_B$, one might hope to use $\Pr[f(R)<a_e]$ as the score of $e$.

However, this naive threshold fails when weights decay rapidly.
For $y_i=1$ and $a_i=2^{n-i}$ ($i=1,\ldots,n$), we have $f(R)<a_i$ if and only if $R$ excludes the first $i$ elements, which occurs with probability $1/(i+1)$.
The total score of $\by$ is therefore $\Theta(\log n)$ rather than at most $1$.

\paragraph{Randomizing the location of the interval.}
The failure above occurs because every tested interval $[0,a_i)$ starts at zero.
Our second idea is to {\em draw the left endpoint from the same distribution as the reference value}.

For a general monotone submodular function $f$, start with two copies of $B$, draw independent scalars $s,t\sim\Unif[0,\Delta]$ for a small parameter $\Delta\in(0,1]$, and independently include each element $e$ in the first copy with probability $ty_e$ and in the second with probability $sy_e$, producing a {\em source} set $S$ and a {\em reference} set $R$.
We define the comparison score of $e$ as
\[
    p_{B,e}:=\Delta\Pr\bigl[f(S)\le f(R)<f(S\cup\{e\})\bigr],
\]
where two comparisons suffice to test this {\em crossing event}.

To see why $\bp_B\cdot\by\le 1$ now holds universally, fix $R$ and imagine starting from $B$ and letting each element $e$ arrive independently with probability $\Delta y_e$ at a uniform time in $[0,\Delta]$.
For any $e$ with $y_e>0$, conditioned on $e$ arriving at time $t$, every other element $j$ has already arrived with probability $ty_j$, so the set just before $e$ arrives has the same distribution as $S$ with $e$ suppressed.
Suppressing $e$ can only increase the chance that adding $e$ causes a crossing.
Averaging over $R$, the probability that $e$ arrives and causes a crossing is therefore at least $y_ep_{B,e}$.
Since monotonicity ensures that at most one arrival crosses $f(R)$, summing over all $e$ yields $\bp_B\cdot\by\le 1$.

\paragraph{The total score of $T$.}
Suppose for intuition that inserting an element always increases $f$ by $a>0$, and that $f(S)$ and $f(R)$ lie in a common interval of length $W\ge a$.
Partitioning this interval into $O(W/a)$ subintervals of length strictly less than $a$, Cauchy--Schwarz implies that the i.i.d.\ random variables $f(S)$ and $f(R)$ fall into the same subinterval with probability $\Omega(a/W)$, and by symmetry at least half of this probability produces a crossing.

For a submodular function, however, $f(e\mid S)$ can vanish even when $f(e\mid B)$ is large.
To control this decay, insert the elements of $T$ into $B$ one by one and allocate $f(T\mid B)$ according to their incremental contributions.
Passing from $B$ to $S$ can only decrease each contribution, yet by monotonicity the {\em total} decrease is at most $f(S)-f(B)$.
This is why we choose a small $\Delta$: the expected increase from $B$ to $S$ (and likewise to $R$) is at most $\Delta U_B/2$.

Let $W>0$ be an upper bound on $\Delta U_B$ and on every original contribution.
Samples $S$ satisfying $f(S)\le f(B)+W$ occur with probability at least $1/2$, and for each such sample the total loss across all contributions is at most $W$.
By averaging, all but $O(W)$ of $f(T\mid B)$ comes from elements that retain at least half of their original contribution in at least half of these samples.
Fixing such an element with original contribution $a>0$ and restricting both $S$ and $R$ to samples of value at most $f(B)+W$ where it retains at least $a/2$ leaves a constant probability mass for each draw while preserving that $S$ and $R$ are i.i.d.
Because adding this element to $S$ increases $f(S)$ by at least $a/2$, the partition argument yields a score of $\Omega(\Delta a/W)$.
Summing over these elements shows that whenever $f(T\mid B)$ is sufficiently large relative to $W$,
\[
    \bp_B\cdot\by\le 1
    \qquad\text{and}\qquad
    \bp_B\cdot\1_T\ge\Omega\left(\frac{\Delta f(T\mid B)}{W}\right).
\]
In particular, whenever $W=\Delta U_B$ is valid, any set with sufficiently large marginal gain relative to $U_B$ achieves a larger total score than $\by$.

\paragraph{Comparison scores for expected marginal gains.}
Returning to continuous greedy, we obtain scores for expected marginal gains by drawing $B\sim R_{\bx}$ and using this shared background for both $S$ and $R$.
The complication is that the scale $U_B$ varies with $B$: even if $U_B$ were always positive, averaging $f(e\mid B)/U_B$ would overweight backgrounds with smaller $U_B$.

Instead, we bound the {\em sum} of scores over $O$ before averaging over $B$.
Recall that
\[
    \E_B[f(O\mid B)]\ge V-F(\bx)
    \qquad\text{and}\qquad
    \E_B[U_B]=\bu(\bx)\cdot\by.
\]
Whenever $F(\bx)<(1-1/e)V$, the remaining gap $V-F(\bx)$ exceeds $V/e$, so since $f(O\mid B)\le V$, with constant probability $f(O\mid B)$ is at least a constant fraction of the gap while $U_B$ is at most a constant multiple of its expectation.
Writing $\bp:=\E_B[\bp_B]$, if every singleton has value at most $\Delta^2V$, we may take $W=\Delta U_B+\Delta^2V$ in the argument above.
Consequently, for $\Delta$ sufficiently small compared with $\alpha$, whenever $\bu(\bx)\cdot\by$ is a sufficiently small fraction of $\alpha(V-F(\bx))$, we are guaranteed $\bp\cdot\by<\alpha\bp\cdot\1_O$.

\Needspace{7\baselineskip}
\subsection{Improving the Comparison Bound via Small Blocks}
\label{sec:overview-blocks}

To match the quantitative tradeoff $\alpha-\bw(\bx)\cdot\by\le\alpha\,\bq\cdot(\alpha\1_O-\by)$ of \Cref{sec:overview-recap}, we must eliminate the constant-factor loss in the singleton bound above.
Suppose, for example, that the probe achieves only half of $\alpha(V-F(\bx))$.
Under the ideal scores of \Cref{sec:overview-recap}, the probe has score $1$ while $\alpha\1_O$ has score at least $2$, so the scaled score advantage $\alpha\,\bq\cdot(\alpha\1_O-\by)$ more than compensates for the $\alpha/2$ shortfall in normalized marginal gain.
By contrast, the singleton bound in \Cref{sec:overview-comparisons} loses a constant factor and may not even distinguish which score is larger.

For a fixed background $B$, that constant-factor loss stems from two sources in the partition argument: pairs of values falling on opposite sides of a partition boundary are ignored even when arbitrarily close, and symmetry counts only half of the pairs within the same subinterval.
Our idea is to {\em insert small groups of elements together}.
Choosing an integer $K$ depending only on $\eps$, we call every nonempty set of at most $K$ elements a {\em block}, let $\cD$ be the family of all blocks, and set $\Delta=1/K$.
A block probe $\by\in[0,1]^{\cD}$ is sampled in the same way as singletons: given $B\sim R_{\bx}$ and independent $t,s\sim\Unif[0,\Delta]$, we independently adjoin each block $T\in\cD$ to $S$ with probability $t\cdot y_T$ and to $R$ with probability $s\cdot y_T$, scoring $T$ by $p_{B,T}:=\Delta\Pr[f(S)\le f(R)<f(S\cup T)\mid B]$.
Writing $A$ for the element--block incidence matrix, the total element demand induced by $\by$ is $(A\by)_e=\sum_{T\ni e}y_T$.

\paragraph{A random prefix.}
Fix the background $B$ and consider a group of $K$ elements of $O$ such that adding any $j$ of them to $S$ increases its value by $ja/K$ for some fixed $a>0$.
Draw a uniformly random permutation of the group and a prefix $T$ of uniformly random length in $\{1,\ldots,K\}$.
If $f(R)$ exceeds $f(S)$ by $a/4$, then at least three quarters of the prefix lengths trigger a crossing.
More generally, for fixed $S$ and $R$ with $h:=f(R)-f(S)\ge 0$,
\[
    \Pr[f(S\cup T)>f(R)]=\Pr[|T|>Kh/a]\ge (1-h/a)_+,
\]
where $(s)_+:=\max\{s,0\}$.
Crucially, $(1-h/a)_+$ equals the normalized overlap of two intervals of length $a$ starting at $f(S)$ and $f(R)$, so closer values yield more crossing prefixes without any partition boundary artifacts.
At any point on the real line, because $f(S)$ and $f(R)$ are i.i.d.\ given $B$, the probability that both intervals cover that point is the square of the probability that one interval covers it, allowing us to lower bound the expected overlap directly via Cauchy--Schwarz.
Moreover, because each element appears in the random prefix with probability $(K+1)/(2K)$, allocating total weight $1$ to each element gives the prefixes total weight nearly $2$, offsetting up to an $O(\Delta)$ loss the factor of $2$ lost by requiring $f(S)\le f(R)$.

For a general submodular function, we order the elements of $O$ once by their baseline incremental contributions $f(o_j\mid O_{j-1})$, partition this fixed ordering into consecutive groups of size $K$, and define $\ystar\in[0,1]^{\cD}$ by placing the random-prefix distribution on each group.
Because this construction depends only on $O$ and $f$, the resulting block mixture $\ystar$ satisfies $A\ystar=\1_O$ and is fixed independently of $\bx$, $\by$, and $B$.
In the analysis for a fixed background $B$, contributions within a group may be unequal and may shrink when moving from $B$ to $S$.
Although monotonicity still bounds the total shrinkage across all groups, even a small loss can wipe out the contribution of a narrow group.
Strictly inside the analysis, we set aside the groups with the smallest contributions: small shrinkage hurts only when $f(S)$ and $f(R)$ are very close, which is precisely where these narrow reserved groups produce enough crossings on average over $(S,R)$ to absorb the shrinkage loss on the remaining groups (\Cref{sec:inequality}).

\paragraph{Averaging over $B$ and the resulting bound.}
It remains to avoid losing a constant factor when averaging over the random background $B\sim R_{\bx}$, where the scale of $S$ and $R$ varies with $B$.
Under the small-singleton assumption (\Cref{assump:small-singleton}), submodular variance concentration ensures that $f(B)\le F(\bx)+\Delta V$ with probability at least $1-\Delta$, so $f(O\mid B)$ stays within $\Delta V$ of the gap $V-F(\bx)$.
Moreover, for each good background $B$, applying the arithmetic--geometric mean inequality {\em pointwise} converts the reciprocal bound on $\bp_B\cdot\ystar$ into a linear combination of $\bp_B\cdot\ystar$ and the expected increment $D_B:=\E[f(S_\Delta)-f(B)\mid B]\le\Delta U_B$, allowing expectation over $B$ to pass straight through without losing a constant factor.
Combined with the universal arrival-time bound $\bp\cdot\by\le 1$, for every block probe $\by\in[0,1]^{\cD}$ and every $\bx$ with $F(\bx)<(1-1/e)V$, the mean block scores $\bp:=\E_B[\bp_B]$ satisfy~\eqref{eq:main-comp-ineq}:
\[
    {\underbrace{\alpha-\bw\cdot A\by}_{\text{shortfall in normalized gain}}}
    \;\le\;
    {\underbrace{\alpha\bp\cdot(\alpha\ystar-\by)}_{\text{advantage in scaled scores}}}
    + O(\Delta),
    \qquad \bw=\frac{\bu(\bx)}{V-F(\bx)}.
\]

\subsection{Learning Feasible Continuous Greedy Directions}
\label{sec:overview-directions}

By the aggregate comparison inequality above, whenever a block probe $\by$ falls short of normalized marginal gain $\alpha$, the fixed mixture $\alpha\ystar$ achieves a strictly higher score under $\bp$, so maximizing $\bp\cdot\bz$ over $A\bz\in P$ would return a feasible direction outscoring $\by$.
Because $\bp$ is measured against the scale generated by $\by$ and every score saturates at $\Delta$, however, a high score under $\bp$ reveals little about the expected marginal gain of a different direction.
Whenever $\by$ induces small fluctuations, such as at $\by=\0$ where $S=R=B$, even elements with arbitrarily small positive marginal gain saturate at nearly full score $\Delta$ and can strictly outscore high-value elements already partially present in $B$, as shown by the explicit example in \Cref{sec:one-trajectory}.
The comparison bound guarantees progress only for the probe $\by$ itself.

Instead, we {\em use the comparison scores to update the probe} along the continuous greedy trajectory, probing blocks more frequently when they regularly trigger crossings.
Placing low-value elements into $\by$ then widens the fluctuations of $S$ and $R$, driving down their own scores while exposing truly high-value elements.
Even under a cardinality constraint of $1$, however, multiple blocks may frequently cause crossings, so the induced demand $A\by$ can easily become infeasible.

\paragraph{Lagrangian decoupling via primal--dual online learning.}
We run the trajectory for $N$ rounds starting from $(\bx_0,\by_0,\blambda_0)=(\0,\0,\0)$.
In round $i$, we query the additive oracle~\eqref{eq:additive-oracle} with element prices $\blambda_i\in[0,K]^E$ to obtain $\bv_i\in P$, update $\bx_{i+1}=\bx_i+\bv_i/N$, and run the block experiment of \Cref{sec:overview-blocks} once at $(\bx_i,\by_i)$: using a single pair $(S,R)$ across all blocks, we record $\widehat p_{i,T}=\Delta$ if $f(S)\le f(R)<f(S\cup T)$ and $0$ otherwise, forming an unbiased score vector $\phat_i\in\{0,\Delta\}^{\cD}$ with conditional mean $\bp_i:=\bp(\bx_i,\by_i)$.
To align with the $\alpha$-scaled score advantage in~\eqref{eq:main-comp-ineq}, holding $\phat_i$ fixed we would ideally maximize $\alpha\phat_i\cdot\by$ over $\by\in[0,1]^{\cD}$ and $\bv\in P$ subject to the supply--demand coupling constraint $A\by\le\bv$.
Because $P$ admits only an additive oracle rather than a projection oracle, we dualize $A\by\le\bv$ with prices $\blambda\in[0,K]^E$ to form the Lagrangian
\[
    \cL_i(\by,\bv,\blambda)
    :=\alpha\phat_i\cdot\by-\blambda\cdot(A\by-\bv)
    =(\alpha\phat_i-A^\top\blambda)\cdot\by+\blambda\cdot\bv.
\]
This decouples the variables completely: $\bv\in P$ appears only in $\blambda_i\cdot\bv$, which is handled projection-free by our $\alpha$-approximate additive oracle, while $\by_i$ and $\blambda_i$ perform coordinatewise box-projected online gradient ascent on $\cL_i$ and $-\cL_i$ with step size $\eta>0$, where the gradient of $-\cL_i$ in $\blambda$ is the constraint violation $A\by_i-\bv_i$ and $\Pi_Q$ denotes Euclidean truncation onto a box $Q$:
\[
    \by_{i+1}=\Pi_{[0,1]^{\cD}}\bigl(\by_i+\eta(\alpha\phat_i-A^\top\blambda_i)\bigr),
    \qquad
    \blambda_{i+1}=\Pi_{[0,K]^E}\bigl(\blambda_i+\eta(A\by_i-\bv_i)\bigr).
\]
Crucially, $\blambda_i$ never observes $f$ and does not attempt to estimate the unidentifiable marginal gains $\bw_i:=\bw(\bx_i)$.
Instead, raising $\lambda_{i,e}$ whenever demand $(A\by_i)_e$ exceeds supply $v_{i,e}$ simultaneously charges blocks containing $e$ a higher bundle price $(A^\top\blambda_i)_T$ and gives $e$ larger weight in the next oracle call.

\paragraph{Primal--dual regret cancellation.}
Let $\bz:=\alpha\ystar\in[0,1]^{\cD}$, so that $A\bz=\alpha\1_O$ by \Cref{sec:overview-blocks}.
For any dual test sequence $\{\bh_i\}\subseteq[0,K]^E$, summing the primal static regret against $\bz$ and the dual dynamic regret against $\{\bh_i\}$ cancels $\blambda_i\cdot A\by_i$ identically:
\[
    {\underbrace{(\alpha\phat_i-A^\top\blambda_i)\cdot(\bz-\by_i)}_{\text{primal static regret}}}
    +
    {\underbrace{(A\by_i-\bv_i)\cdot(\bh_i-\blambda_i)}_{\text{dual dynamic regret}}}
    =
    \alpha\phat_i\cdot(\bz-\by_i)
    +
    \bh_i\cdot(A\by_i-\bv_i)
    +
    \blambda_i\cdot(\bv_i-\alpha\1_O).
\]
Since the additive oracle guarantees $\blambda_i\cdot(\bv_i-\alpha\1_O)\ge0$, applying Zinkevich's projected gradient analysis~\cite{Zin03} to both updates and concentrating the zero-mean noise $\alpha(\bp_i-\phat_i)\cdot(\bz-\by_i)$ shows that, with high probability, $\frac{\alpha}{N}\sum_i\bp_i\cdot(\bz-\by_i)\le\frac1N\sum_i\bh_i\cdot(\bv_i-A\by_i)+O(\Delta)$ holds {\em simultaneously} for all low-variation sequences $\{\bh_i\}\subseteq[0,K]^E$ (\Cref{lem:two-updates}), including trajectory-dependent sequences.
Because \Cref{assump:small-singleton} implies $f(\{e\})\le V$, unless some iterate already reaches $(1-e^{-\alpha})V$, each normalized marginal $w_{i,e}=(u_e(\bx_i)/V)\cdot\bigl(V/(V-F(\bx_i))\bigr)$ is the product of a factor in $[0,1]$ that is nonincreasing by diminishing returns and a nondecreasing factor in $[1,e]$.
Each coordinate therefore has total variation $O(1)$, giving $\ell_1$ path length $O(n)$ that is absorbed into $O(\Delta)$ for large $N$, so testing against $\bh_i=\bw_i$ yields
\[
    {\underbrace{\frac{\alpha}{N}\sum_{i=0}^{N-1}\bp_i\cdot(\alpha\ystar-\by_i)}_{\text{advantage in scaled scores}}}
    \;\le\;
    {\underbrace{\frac{1}{N}\sum_{i=0}^{N-1}\bw_i\cdot(\bv_i-A\by_i)}_{\text{difference in normalized gain}}}
    + O(\Delta).
\]

\subsection{Recovering the Classical Approximation Ratio}
\label{sec:overview-ratio}

Starting from $\bx_0=\0$ and taking a step $\bv_i/N$ in each of $N$ rounds yields a terminal point $\bx_N=\frac{1}{N}\sum_{i=0}^{N-1}\bv_i\in P$.
Averaging the aggregate comparison inequality of \Cref{sec:overview-blocks} across rounds and substituting the score-advantage bound from \Cref{sec:overview-directions} cancels both $\alpha\bp_i\cdot(\alpha\ystar-\by_i)$ and $\bw_i\cdot A\by_i$, leaving only the normalized marginal gains along the feasible directions $\bv_i$.

Under \Cref{assump:small-singleton}, we therefore obtain that with probability at least $1-\eps/8$, either some iterate already achieves value at least $(1-e^{-\alpha})V$, or
\[
    \frac{1}{N}\sum_{i=0}^{N-1}
    \frac{\bu(\bx_i)\cdot\bv_i}{V-F(\bx_i)}
    \ge\alpha-O(\Delta).
\]
This {\em average} bound suffices because the $i$-th summand divided by $N$ lower bounds the fraction of the remaining gap closed in round $i$, up to a second-order discretization error.
Closing a fraction $z$ of the gap leaves a factor $1-z\le e^{-z}$, so multiplying across all $N$ rounds recovers the classical exponential decay even if individual rounds make little progress.
Choosing $K$ and $N$ sufficiently large, and using monotonicity of $F$ if an earlier iterate already reached $(1-e^{-\alpha})V$, yields $F(\bx_N)\ge(1-e^{-\alpha}-\eps/4)V$ (\Cref{prop:terminal}).

\subsection{Handling Large Singletons and Rounding Fractional Solutions}
\label{sec:overview-roadmap}

\Cref{sec:fractional} develops the full algorithm and analysis assuming the comparison bound proved in \Cref{sec:inequality}.
Two steps then complete the framework: removing the small-singleton assumption and rounding to integral sets.

\paragraph{Removing the small-singleton assumption.}
Ordering the elements of $O$ greedily by marginal gain, we guess a short prefix $C$, called the {\em seed}, together with the next element, if any.
When a next element exists, we form the residual universe $U$ by discarding all elements outside $C$ whose marginal gain at $C$ exceeds its gain, retaining all of $O\setminus C$ for the correct guess.
Otherwise, we take $U=\emptyset$.
By diminishing returns, a sufficiently long prefix ensures that either $C$ already captures almost all of $V$, or the residual instance satisfies the small-singleton assumption.

Residual gains can be compared simply by adjoining $C$ to both queried sets.
The difficulty is that even if $C$ is known to be feasible, a single global $\alpha$-approximate additive oracle on $P$ cannot in general be used as a black box to optimize over the contracted face $\{\bz\in[0,1]^U:\1_C+\bz\in P\}$.
Indeed, for $\alpha<1$, upweighting $C$ can allow an approximate oracle to satisfy its guarantee on $C$ alone, and on scaled polytopes $bP$ with $b<1$ this contracted face is empty whenever $C\ne\emptyset$.
Our primal--dual framework avoids contraction altogether by restricting the probe to blocks inside $U$, where $A_U$ restricts $A$ to those blocks, and tightening the coupling constraint to $A_U\by+\alpha\1_C\le\bv$, which adds the fixed demand $\alpha\1_C$ to the price update while continuing to query the same global additive oracle on $P$.
Every guess therefore outputs a feasible average $\bx_N\in P$.
Moreover, because \Cref{lem:two-updates} holds {\em simultaneously} for all low-variation dual test sequences on a single high-probability event, for the correct guess we can always test the trajectory against the {\em static} indicator $K\1_D$ on under-supplied seed elements $D=\{e\in C:x_{N,e}<\alpha\}$.
Mirroring the long-term constraint violation argument in constrained online convex optimization, dividing by the price cap $K=1/\Delta$ forces $\sum_{e\in C}(\alpha-x_{N,e})_+\le 2\Delta$ and secures almost an $\alpha$ fraction of the seed's value.
Whenever the residual value $V-f(C)$ is at least $\Delta V$, we simultaneously test the same trajectory against the {\em dynamic} sequence of residual normalized marginals on $U$, whereas for $V-f(C)<\Delta V$ the seed contribution alone already suffices.

For fixed $\eps$, enumerating all guesses produces a polynomial-size list of feasible points, and taking the union of independent repetitions boosts the probability that some candidate reaches $(1-e^{-\alpha}-\eps)V$ to at least $1-\delta$.
When $\alpha=1$ and the designated trial succeeds, a fresh sample from its terminal point contains the entire seed with probability at least $1-2\Delta$, and combined with lower-tail concentration of the residual value, this enables selecting a single point by comparing lower empirical quantiles (\Cref{sec:seeds}).

\paragraph{Rounding the fractional solutions.}
To obtain an integral solution, we independently round every candidate in the list and select the best resulting set by comparisons.
Whenever a rounding procedure requires points in $bP$, we scale each direction by $b$ immediately upon receiving it from the additive oracle and replace $\alpha$ by $b\alpha$ in the score scaling and seed demand (\Cref{sec:prelim-directions}).
In \Cref{sec:rounding}, we instantiate this pipeline with swap rounding for matroids~\cite{CVZ10} and monotone contention resolution schemes~\cite{CVZ14}, and for any constant number of knapsack constraints we further use the explicit item sizes to enumerate a small feasible set before rounding the remaining small items, achieving an expected $(1-1/e-\eps)$-approximation in both matroid and knapsack settings.

%% file: 40-fractional.tex
\Needspace{10\baselineskip}
\section{Comparison-Based Continuous Greedy under Small Singletons}
\label{sec:fractional}

We now formalize and analyze the algorithm outlined in \Cref{sec:overview-blocks,sec:overview-directions,sec:overview-ratio} under the temporary working assumption that all singletons have small value.
As in \Cref{sec:prelim-directions}, we take $f$ to be normalized, state all bounds for a fixed comparator set $O\subseteq E$ with $V=f(O)>0$, and rely on the additive oracle solely through~\eqref{eq:relaxed-oracle}.

\begin{assumption}[Small Singletons]
\label{assump:small-singleton}
Given an integer $K \ge \lceil 16384/\eps \rceil$, set $\Delta := 1/K$ and $\nu := \Delta^5/4$. For the normalized monotone submodular function $f \colon 2^E \to \R_{\ge 0}$ and the comparator $O \subseteq E$ with $V = f(O) > 0$, every element satisfies
\[
  f(\{e\}) \;\le\; \nu V \qquad (\forall e \in E).
\]
\end{assumption}

We remove \Cref{assump:small-singleton} in \Cref{sec:seeds} via partial enumeration over a bounded seed while continuing to use the same global additive oracle on $P$.

\subsection{The Algorithm and the Aggregate Comparison Inequality}
\label{sec:one-trajectory}

Following the block probes of \Cref{sec:overview-blocks} and the primal--dual framework of \Cref{sec:overview-directions}, let $\cD:=\{T\subseteq E:1\le |T|\le K\}$ be the family of nonempty blocks of size at most $K$, let $m:=|\cD|$, and let $A\in\{0,1\}^{E\times\cD}$ denote the element--block incidence matrix ($A_{eT}:=\1\{e\in T\}$).
For a block probe $\by\in[0,1]^{\cD}$ and element prices $\blambda\in[0,K]^E$, the induced demand for element $e$ is $(A\by)_e=\sum_{T\ni e}y_T$, and the bundle price of block $T$ is $(A^\top\blambda)_T=\sum_{e\in T}\lambda_e$.

\paragraph{The comparison scores.}
Using the self-generated threshold experiment of \Cref{sec:overview-comparisons}, given $\bx\in[0,1]^E$ and $\by\in[0,1]^{\cD}$, sample a background $B\sim R_{\bx}$ and independent scalars $t,s\sim\Unif[0,\Delta]$.
Starting from $S=R=B$, independently adjoin each block $T\in\cD$ to $S$ with probability $t\cdot y_T$ and to $R$ with probability $s\cdot y_T$.
Using the same pair $(S,R)$ across all blocks, define the sampled and mean comparison scores by
\[
    \widehat p_T:=\Delta\,\1\{f(S)\le f(R)<f(S\cup T)\},
    \qquad
    p_T(\bx,\by):=\E[\widehat p_T].
\]
Because the initial check $f(S)\le f(R)$ is shared by all blocks, generating $\phat$ requires at most $m+1$ comparisons.

Crucially, because $\by$ generates the scores $\phat$, maximizing $\phat\cdot\bz$ directly over $\bz\in[0,1]^{\cD}$ with $A\bz\in P$ can produce a direction $A\bz$ with arbitrarily small normalized marginal gain, even if the exact mean scores $\bp(\bx,\by)$ were known.
To see why, consider a cardinality constraint of $k$ ($P=\{\bv\in[0,1]^E:\sum_e v_e\le k\}$) and an additive function with $k$ heavy elements of weight $1$ and $k$ light elements of weight $a\in(0,1/2)$.
Let $O$ be the $k$ heavy elements, so $V=k$ and \Cref{assump:small-singleton} holds whenever $k\ge 1/\nu$.
At initialization ($\bx_0=\0$, $\by_0=\0$), we have $S=R=\emptyset$ and $\widehat p_{0,T}=\Delta$ for every block $T$.
Since $\sum_T z_T\le\sum_e(A\bz)_e\le k$, assigning weight $1$ to the $k$ light singleton blocks maximizes the sampled score while attaining only $\bw(\0)\cdot A\bz=a$.

In fact, even the mean scores can strictly favor the light elements.
On the same instance at $\bx=\frac12\1_O$ and $\by=\0$, we have $S=R=B$, so a singleton triggers a crossing if and only if it is absent from $B$.
Each light element therefore has mean score $\Delta$ and expected marginal gain $a$, whereas each heavy element has mean score $\Delta/2$ and expected marginal gain $1/2$.
Because putting unit weight on any block $T$ consumes $|T|$ units of budget and yields mean score at most $\Delta$, the unique maximizer of the mean score selects the $k$ light singleton blocks, achieving normalized marginal gain only $2a$ compared with $\bw(\bx)\cdot\1_O=1$.

\paragraph{Updating the probe and the prices.}
To avoid this pitfall, we instead use the scores generated at $\by_i$ to update the probe iteratively.
Ideally, we would enforce $A\by_i\le\bv_i$ in every round so that $\bw(\bx_i)\cdot\bv_i\ge\bw(\bx_i)\cdot A\by_i$ whenever $F(\bx_i)<V$.
Because our $\alpha$-approximate additive oracle for $P$ does not support projection onto $\{(\by,\bv):A\by\le\bv,\;\bv\in P\}$, we dualize this coupling constraint with nonnegative element prices $\blambda\in[0,K]^E$, charging the probe for the elements it demands and crediting the feasible direction for the elements it supplies.
Holding $\phat_i$ fixed yields the Lagrangian
\begin{equation}
  \cL_i(\by,\bv,\blambda)
  :=\alpha\phat_i\cdot\by-\blambda\cdot(A\by-\bv)
  =(\alpha\phat_i-A^\top\blambda)\cdot\by+\blambda\cdot\bv.
  \label{eq:online-lagrangian}
\end{equation}
Since $\bv$ appears only in $\blambda\cdot\bv$, we can query the additive oracle with $\blambda_i$ before sampling $\phat_i$, obtaining a direction $\bv_i\in P$ satisfying $\blambda_i\cdot\bv_i\ge\alpha\blambda_i\cdot\1_O$ by~\eqref{eq:relaxed-oracle}.

\begin{algorithm}[t]
\caption{Continuous greedy with comparisons}
\label{alg:cg}
\begin{algorithmic}[1]
  \Require Arbitrary-set comparison oracle for $f$, additive oracle~\eqref{eq:additive-oracle}, $\alpha \in (0,1]$, $\eps \in (0, 1/8]$.
  \Ensure Fractional point $\bx_N \in P$ and directions $(\bv_0, \dots, \bv_{N-1})$.
  \State Choose $K, N, \eta$ as in \Cref{app:params} and set $\Delta \gets 1/K$.
  \State Initialize $\bx_0 \gets \0$, $\by_0 \gets \0$, $\blambda_0 \gets \0$.
  \For{$i = 0, 1, \dots, N-1$}
    \State Query the additive oracle~\eqref{eq:additive-oracle} with weights $\blambda_i$ to obtain $\bv_i \in P$.
    \State $\bx_{i+1} \gets \bx_i + \bv_i / N$.
    \State Sample $B \sim R_{\bx_i}$ and independent $t, s \sim \Unif[0, \Delta]$, and set $S \gets B$, $R \gets B$.
    \For{each block $T \in \cD$}
      \State Independently (given $B, t, s$), set $S \gets S \cup T$ with probability $t \cdot y_{i,T}$ and $R \gets R \cup T$ with probability $s \cdot y_{i,T}$.
    \EndFor
    \State Initialize $\phat_i \gets \0$.
    \If{$f(S) \le f(R)$}
      \For{each block $T \in \cD$}
        \If{$f(S \cup T) > f(R)$}
          \State $\widehat{p}_{i,T} \gets \Delta$.
        \EndIf
      \EndFor
    \EndIf
    \State $\by_{i+1} \gets \Pi_{[0,1]^{\cD}}\!\bigl(\by_i + \eta(\alpha \phat_i - A^\top \blambda_i)\bigr)$.
    \State $\blambda_{i+1} \gets \Pi_{[0,K]^E}\!\bigl(\blambda_i + \eta(A\by_i - \bv_i)\bigr)$.
  \EndFor
  \State \Return $\bx_N = \frac{1}{N}\sum_{i=0}^{N-1} \bv_i$ together with $(\bv_0, \dots, \bv_{N-1})$.
\end{algorithmic}
\end{algorithm}

In each round $i$, \Cref{alg:cg} moves by $\bv_i/N$, runs one self-generated threshold experiment at $(\bx_i,\by_i)$, and applies Zinkevich's projected gradient update~\cite{Zin03} to~\eqref{eq:online-lagrangian}: an ascent step in $\by$ and a descent step in $\blambda$, both evaluated at $(\by_i,\bv_i,\blambda_i)$.
Here $\Pi_Q$ denotes Euclidean projection onto a closed box $Q$, which acts by coordinatewise truncation.
Before truncation, a block's probe weight rises whenever its scaled score exceeds its bundle price, while an element's price rises whenever demand exceeds supply, simultaneously making blocks containing that element more expensive and giving it greater weight in the next oracle call.
By convexity of $P$ and nonnegativity of the directions, $\bx_i\in(i/N)P$ and $\bx_i\le\bx_{i+1}$ for every $i<N$, with $\bx_N\in P$.
Explicit parameter choices and the finite-precision implementation are given in \Cref{app:impl}.

\paragraph{The aggregate comparison inequality.}
The next lemma, proved in \Cref{sec:inequality}, relates the mean scores $\bp(\bx,\by)$ to the normalized marginal gain of the probe $\by$ that generated them.
Crucially, a {\em single} fixed block mixture $\ystar$ represents $O$ simultaneously across all $\bx$ and $\by$.

\begin{lemma}[Aggregate Comparison Inequality]
\label{lem:comp-ineq}
For every normalized monotone submodular $f$ and set $O \subseteq E$ with $V = f(O) > 0$ satisfying \Cref{assump:small-singleton}, there exists a single vector $\ystar \in [0,1]^{\cD}$ with $A\ystar = \1_O$ having the following two properties:
\begin{enumerate}[label=(\alph*),leftmargin=2em,itemsep=2pt,topsep=2pt]
  \item For all $\bx \in [0,1]^E$ and $\by \in [0,1]^{\cD}$, $\bp(\bx, \by) \cdot \by \le 1$. This holds for any monotone objective $f$, regardless of \Cref{assump:small-singleton} or $V$.
  \item For every $\bx \in [0,1]^E$ with $F(\bx) < (1 - 1/e)V$, every $\by \in [0,1]^{\cD}$, and every $0 < \beta \le 1$,
  \[
    \bw(\bx) \cdot A\by + 3200\Delta \;\ge\; 2\beta - \beta^2\, \bp(\bx, \by) \cdot \ystar.
  \]
\end{enumerate}
\end{lemma}

Setting $\beta=\alpha$ in \Cref{lem:comp-ineq}(b) and subtracting at most $\alpha$ via part~(a) yields, for every $\bx$ with $F(\bx)<(1-1/e)V$,
\begin{equation}
  \bw(\bx) \cdot A\by \;+\; \alpha\,\bp(\bx, \by) \cdot (\alpha\ystar - \by) \;\ge\; \alpha - 3200\Delta.
  \label{eq:main-comp-ineq}
\end{equation}
Thus, whenever the probe's normalized marginal gain falls short of $\alpha$, the scaled score advantage of $\alpha\ystar$ over $\by$ covers the shortfall up to $3200\Delta$.
Because $\ystar$ is fixed and $\by_i$ is determined before $\phat_i$ is sampled, conditioning on the history prior to round $i$ gives
\[
    \E\bigl[\phat_i\cdot(\alpha\ystar-\by_i)\mid\text{past}\bigr]
    =\bp(\bx_i,\by_i)\cdot(\alpha\ystar-\by_i),
\]
so a single sampled score vector per round provides an unbiased estimate of the score difference in~\eqref{eq:main-comp-ineq}.
Since $A(\alpha\ystar)=\alpha\1_O$, the additive oracle gives $\blambda_i\cdot\bv_i\ge\blambda_i\cdot A(\alpha\ystar)$.
In \Cref{sec:two-updates}, we combine the probe and price updates to show that, with probability at least $1-\eps/8$, either some iterate reaches value $(1-e^{-\alpha})V$ or the average scaled score advantage of $\alpha\ystar$ is bounded above by $\frac1N\sum_{i=0}^{N-1}\bw(\bx_i)\cdot(\bv_i-A\by_i)+2\Delta$.

\subsection{Approximation Analysis via Online Learning}
\label{sec:two-updates}

Write $\bp_i:=\bp(\bx_i,\by_i)$ and $\bw_i:=\bw(\bx_i)$ whenever defined.
To lower bound the average of $\bw_i\cdot\bv_i$ across all rounds, for any $i$ with $F(\bx_i)<(1-1/e)V$ we rewrite~\eqref{eq:main-comp-ineq} as
\begin{equation}
  \alpha-\bw_i\cdot\bv_i
  \;\le\;3200\Delta+\alpha\,\bp_i\cdot(\alpha\ystar-\by_i)
  -\bw_i\cdot(\bv_i-A\by_i).
  \label{eq:shortfall}
\end{equation}
As outlined in \Cref{sec:overview-directions}, combining the probe and price updates cancels $\blambda_i$ and bridges the last two terms {\em on average}: up to a small regret term, the probe update bounds the scaled score advantage of $\alpha\ystar$ by the price difference $\blambda_i\cdot(\bv_i-A\by_i)$, and the price update transfers this bound from $\blambda_i$ to $\bw_i$.

To reuse this analysis in \Cref{sec:seeds}, where probes are restricted to a residual universe $U\subseteq E$ with a fixed seed demand $\bd$ on $E\setminus U$, let $\cD_U:=\{T\in\cD:T\subseteq U\}$ and let $A_U$ consist of the columns of $A$ indexed by $\cD_U$, so that $A_U\by$ vanishes outside $U$.
Because the proof below depends only on the range and conditional means of the scores, we state the lemma in this general form and apply it here with $U=E$, $\bd=\0$, and $\bz=\alpha\ystar$.

\begin{lemma}[Cumulative Progress of the Two Updates]
\label{lem:two-updates}
Fix $U\subseteq E$, a vector $\bd\in[0,1]^E$ supported on $E\setminus U$, and a fixed benchmark $\bz\in[0,1]^{\cD_U}$ satisfying $A_U\bz+\bd=\alpha\1_O$.
Using the parameters of \Cref{app:params} for $E$, initialize $\by_0=\0$ and $\blambda_0=\0$.
In each round $i=0,\ldots,N-1$, let $\bv_i\in[0,1]^E$ satisfy~\eqref{eq:relaxed-oracle} at prices $\blambda_i$, let $\phat_i\in[0,\Delta]^{\cD_U}$ be any random score vector generated in round $i$ with conditional mean $\bp_i$ given the history before the round, and perform the updates
\[
\begin{aligned}
    \by_{i+1}&=\Pi_{[0,1]^{\cD_U}}\bigl(\by_i+\eta(\alpha\phat_i-A_U^\top\blambda_i)\bigr),\\
    \blambda_{i+1}&=\Pi_{[0,K]^E}\bigl(\blambda_i+\eta(A_U\by_i+\bd-\bv_i)\bigr).
\end{aligned}
\]
Then, with probability at least $1-\eps/8$,
\begin{equation}
    \frac{\alpha}{N}\sum_{i=0}^{N-1}\bp_i\cdot(\bz-\by_i)
    \;\le\;\frac1N\sum_{i=0}^{N-1}\bh_i\cdot(\bv_i-A_U\by_i-\bd)+2\Delta
    \label{eq:two-updates-bound}
\end{equation}
holds simultaneously for all sequences $\bh_0,\ldots,\bh_{N-1}\in[0,K]^E$ satisfying
$\sum_{i=0}^{N-2}\|\bh_{i+1}-\bh_i\|_1\le 6n$.
\end{lemma}

\begin{proof}
We first bound the two updates deterministically for any realization of the scores $\phat_i\in[0,\Delta]^{\cD_U}$, and then replace $\phat_i$ by $\bp_i$ via concentration.
Throughout the proof, we abbreviate $\sum_{i=0}^{N-1}$ as $\sum_i$.

\paragraph{The probe update.}
Recall from~\eqref{eq:online-lagrangian} that $\ba_i:=\alpha\phat_i-A_U^\top\blambda_i$ represents the net scaled scores of the blocks {\em after paying for their constituent elements}.
Since $A_U\bz+\bd=\alpha\1_O$, \eqref{eq:relaxed-oracle} gives $\blambda_i\cdot(A_U\bz+\bd)\le\blambda_i\cdot\bv_i$, and therefore
\begin{equation}
\begin{aligned}
    \alpha\phat_i\cdot(\bz-\by_i)
    &=\ba_i\cdot(\bz-\by_i)+\blambda_i\cdot(A_U\bz-A_U\by_i)\\
    &\le\ba_i\cdot(\bz-\by_i)+\blambda_i\cdot(\bv_i-A_U\by_i-\bd).
\end{aligned}
\label{eq:coupling-identity}
\end{equation}
To control $\sum_i\ba_i\cdot(\bz-\by_i)$, we invoke Zinkevich's projected gradient analysis~\cite[Sections~2.1 and~2.2]{Zin03}: for any closed box $Q$, update $\bq^+=\Pi_Q(\bq+\eta\ba)$, and comparator $\bh\in Q$, expanding $\|\bq^+-\bh\|_2^2\le\|\bq+\eta\ba-\bh\|_2^2$ gives
\begin{equation}
    \ba\cdot(\bh-\bq)
    \;\le\;\frac{\|\bq-\bh\|_2^2-\|\bq^+-\bh\|_2^2}{2\eta}
    +\frac{\eta}{2}\|\ba\|_2^2.
    \label{eq:proj-step}
\end{equation}
Applying~\eqref{eq:proj-step} with $\bq=\by_i$, $\ba=\ba_i$, and the fixed comparator $\bh=\bz$, the squared distances telescope across rounds.
Since $\|\by_0-\bz\|_2^2\le m$ and each block has scaled score at most $\Delta$ and price at most $Kn$, giving $\|\ba_i\|_2^2\le mK^2n^2$, summing~\eqref{eq:coupling-identity} yields
\[
    \frac{\alpha}{N}\sum_i\phat_i\cdot(\bz-\by_i)
    \;\le\;\frac1N\sum_i\blambda_i\cdot(\bv_i-A_U\by_i-\bd)
    +\frac{m}{2\eta N}+\frac{\eta mK^2n^2}{2}.
\]

\paragraph{The price update.}
The inequality above shows that whenever our probes earn less in scaled scores than $\bz$ on average, the total cost of supply must exceed that of demand by at least the deficit, up to a small error.
We next transfer this guarantee from the algorithm's prices $\blambda_i$ to any low-variation test sequence $\bh_i$.

Notice that the price update takes a projected gradient descent step on $\blambda\mapsto\blambda\cdot(\bv_i-A_U\by_i-\bd)$, or equivalently, ascent on demand minus supply.
Applying~\eqref{eq:proj-step} with $\bq=\blambda_i$, $\ba=A_U\by_i+\bd-\bv_i$, and $\bh=\bh_i$ gives left-hand side $(\blambda_i-\bh_i)\cdot(\bv_i-A_U\by_i-\bd)$.
Because $\bh_i$ may vary across rounds, the squared distances do not telescope directly.
Instead, since $\blambda_{i+1},\bh_i,\bh_{i+1}\in[0,K]^E$ implies $|2\lambda_{i+1,e}-h_{i+1,e}-h_{i,e}|\le 2K$ for every $e\in E$, expanding coordinatewise via $a^2-b^2=(a-b)(a+b)$ gives
\[
    \|\blambda_{i+1}-\bh_{i+1}\|_2^2-\|\blambda_{i+1}-\bh_i\|_2^2
    =\sum_{e\in E}(h_{i,e}-h_{i+1,e})(2\lambda_{i+1,e}-h_{i+1,e}-h_{i,e})
    \;\le\;2K\|\bh_{i+1}-\bh_i\|_1.
\]
Summing~\eqref{eq:proj-step} over all rounds, the variation in $\bh_i$ adds at most $2K\cdot 6n=12Kn$ to the numerator of the telescoping term.
Furthermore, $\|\blambda_0-\bh_0\|_2^2\le K^2n$ and $\|A_U\by_i+\bd-\bv_i\|_2^2\le nm^2$, since $A_U\by_i$ and $\bd$ have disjoint supports and each element's demand is at most $m$.
Consequently,
\[
    \frac1N\sum_i\blambda_i\cdot(\bv_i-A_U\by_i-\bd)
    \;\le\;\frac1N\sum_i\bh_i\cdot(\bv_i-A_U\by_i-\bd)
    +\frac{K^2n+12Kn}{2\eta N}+\frac{\eta nm^2}{2}.
\]
Combining the probe and price bounds cancels $\blambda_i$, and by \Cref{app:params} the two deterministic error terms sum to at most $\Delta$.

\paragraph{From sampled scores to mean scores.}
It remains to pass from $\phat_i$ to $\bp_i$.
Define $Z_i:=\alpha(\bp_i-\phat_i)\cdot(\bz-\by_i)$.
Because $\bz$ is fixed and $\by_i$ is determined before $\phat_i$ is drawn, $\E[Z_i\mid\text{past}]=0$, which gives $\E[Z_iZ_j]=0$ for all $j<i$.
Since $|Z_i|\le m\Delta$, Chebyshev's inequality and \Cref{app:params} yield
\[
    \Prob\left[\sum_i Z_i>N\Delta\right]
    \;\le\;\frac{\sum_i\E[Z_i^2]}{N^2\Delta^2}
    \;\le\;\frac{m^2}{N}\;\le\;\frac{\eps}{8}.
\]
Except with probability at most $\eps/8$, replacing $\phat_i$ by $\bp_i$ therefore increases the average score advantage of $\bz$ by at most $\Delta$, establishing~\eqref{eq:two-updates-bound}.
Because $Z_i$ depends only on the fixed vector $\bz$ and not on $\{\bh_i\}$, this high-probability event holds simultaneously for all permitted sequences $\{\bh_i\}$, even when chosen adaptively after the trajectory completes.
\end{proof}

To apply \Cref{lem:two-updates} with $\bh_i=\bw_i$, it remains to bound the total variation of the normalized marginal gains along the trajectory.

\begin{theorem}[Approximation Guarantee under Small Singletons]
\label{prop:terminal}
Under \Cref{assump:small-singleton} and~\eqref{eq:relaxed-oracle}, \Cref{alg:cg} returns $\bx_N \in P$ satisfying
\[
  F(\bx_N) \;\ge\; \bigl(1 - e^{-\alpha} - \eps/4\bigr) V
\]
with probability at least $1 - \eps/8$.
\end{theorem}

\begin{proof}
Apply \Cref{lem:two-updates} with $U=E$, $\bd=\0$, and $\bz=\alpha\ystar$, where $\ystar$ is the fixed block mixture from \Cref{lem:comp-ineq} (so $A_E\bz=A(\alpha\ystar)=\alpha\1_O$), and condition on its event, which occurs with probability at least $1-\eps/8$.
If $F(\bx_i)\ge(1-e^{-\alpha})V$ for some $i\in\{0,\ldots,N\}$, monotonicity along the nondecreasing trajectory completes the proof.
Otherwise, the remaining gap $r_i:=V-F(\bx_i)$ satisfies $r_i>e^{-\alpha}V\ge V/e>0$ for every $i\in\{0,\ldots,N\}$, so~\eqref{eq:shortfall} holds in every round and $r_N$ stays strictly positive.

\paragraph{Using the normalized marginal gains as prices.}
Fix an element $j\in E$.
Although $w_{i,j}$ need not be monotone in $i$, we can factor it as the product of two monotone sequences:
\[
    w_{i,j}=\frac{u_j(\bx_i)}{V}\cdot\frac{V}{r_i}.
\]
Coupling all product samples $R_{\bx_i}$ via shared independent uniform draws in $[0,1]^E$ gives $R_{\bx_i}\subseteq R_{\bx_{i+1}}$ since $\bx_i\le\bx_{i+1}$.
By submodularity and \Cref{assump:small-singleton}, the first factor is nonincreasing and lies in $[0,f(\{j\})/V]\subseteq[0,1]$, while the second factor is nondecreasing and lies in $[1,e]$.
In particular, $\bw_i\in[0,e]^E\subseteq[0,K]^E$.
Set $a_i:=u_j(\bx_i)/V\in[0,1]$ and $b_i:=V/r_i\in[1,e]$.
By the triangle inequality,
\[
    |w_{i+1,j}-w_{i,j}|
    =\bigl|(a_{i+1}-a_i)b_{i+1}+a_i(b_{i+1}-b_i)\bigr|
    \le e(a_i-a_{i+1})+(b_{i+1}-b_i).
\]
Summing over $i=0,\ldots,N-2$ telescopes both terms and gives
\[
    \sum_{i=0}^{N-2}|w_{i+1,j}-w_{i,j}|
    \;\le\; e(a_0-a_{N-1})+(b_{N-1}-b_0)
    \;\le\; e\cdot 1+(e-1)=2e-1<6.
\]
Summing over $j\in E$ yields $\sum_{i=0}^{N-2}\|\bw_{i+1}-\bw_i\|_1\le 6n$, permitting the choice $\bh_i=\bw_i$ in~\eqref{eq:two-updates-bound}.
Averaging~\eqref{eq:shortfall} over all rounds and substituting~\eqref{eq:two-updates-bound} cancels the terms involving $\bw_i\cdot(\bv_i-A\by_i)$ and yields
\begin{equation}
    \frac1N\sum_{i=0}^{N-1}\bw_i\cdot\bv_i\;\ge\;\alpha-3202\Delta.
    \label{eq:cumul-progress}
\end{equation}

\paragraph{Bounding the remaining gap.}
As in \Cref{sec:overview-ratio}, we track the fraction of the remaining gap closed in each round.
Recall that $\nabla F(\bx_i)\ge\bu(\bx_i)$ and that the diagonal entries of the Hessian of $F$ vanish.
For distinct elements $e\ne j$, the mixed partial derivative $\partial^2_{ej}F(\bx)$ is the expected change in the marginal gain of $e$ when $j$ is added to $R_{\bx}\setminus\{e,j\}$, which lies in $[-f(\{e\}),0]\subseteq[-V,0]$ by monotonicity, submodularity, and \Cref{assump:small-singleton}.
Applying Taylor's theorem along $\bx_{i+1}-\bx_i=\bv_i/N$ with $\bv_i\in[0,1]^E$ therefore gives
\[
    F(\bx_{i+1})-F(\bx_i)
    \;\ge\;\frac{\bu(\bx_i)\cdot\bv_i}{N}
          -\frac{V}{2N^2}\sum_{e\ne j}v_{i,e}v_{i,j}
    \;\ge\;\frac{\bu(\bx_i)\cdot\bv_i}{N}-\frac{n^2V}{2N^2}.
\]
Because the fraction of the gap closed in round $i$ is $1-r_{i+1}/r_i\in[0,1)$, applying $-\log(1-z)\ge z$ together with $r_i>V/e$ yields
\[
    \log\frac{r_i}{r_{i+1}}
    \;\ge\;\frac{F(\bx_{i+1})-F(\bx_i)}{r_i}
    \;\ge\;\frac{\bw_i\cdot\bv_i}{N}-\frac{e n^2}{2N^2}.
\]
Summing from $i=0$ to $N-1$ (with $r_0=V$) and applying~\eqref{eq:cumul-progress} and \Cref{app:params} gives
\[
    \log\frac{V}{r_N}
    \;\ge\;\frac1N\sum_{i=0}^{N-1}\bw_i\cdot\bv_i-\frac{e n^2}{2N}
    \;\ge\;\alpha-3204\Delta.
\]
Since $r_N\le r_0=V$, we have $\log(V/r_N)\ge(\alpha-3204\Delta)_+\ge 0$, where $(\alpha-3204\Delta)_+$ differs from $\alpha$ by at most $3204\Delta$.
Because $s\mapsto 1-e^{-s}$ is increasing and $1$-Lipschitz on $[0,\infty)$ and $3204\Delta\le\eps/4$, we conclude that
\[
    \frac{F(\bx_N)}{V}
    =1-\frac{r_N}{V}
    \;\ge\;1-e^{-(\alpha-3204\Delta)_+}
    \;\ge\;1-e^{-\alpha}-3204\Delta
    \;\ge\;1-e^{-\alpha}-\frac{\eps}{4}.\qedhere
\]
\end{proof}

%% file: 50-inequality.tex
\section{Proof of the Aggregate Comparison Inequality}
\label{sec:inequality}

This section gives a complete, self-contained proof of \Cref{lem:comp-ineq}.
Fix $\bx\in[0,1]^E$ and $\by\in[0,1]^{\cD}$. For any deterministic background $B\subseteq E$, let $\bp_B\in[0,\Delta]^{\cD}$ denote the vector of mean comparison scores obtained by running the block experiment starting from $B$, so that $\bp(\bx,\by)=\E_{B\sim R_{\bx}}[\bp_B]$. The quantity $D_B$ introduced below is likewise defined for every deterministic $B$.

\subsection{Conditioning on the Common Background and Submodular Variance}
\label{sec:cond-bg}

Conditioned on $B$, the source $S$ and the reference $R$ are independent and identically distributed.
We first prove the universal upper bound $\bp_B\cdot\by\le 1$, and then reduce \Cref{lem:comp-ineq}(b) to a conditional lower bound on $\bp_B\cdot\ystar$ for a fixed block mixture on $O$.

\paragraph{The total score of the probe.}
Fix $B$ and draw $R$ as in \Cref{alg:cg}.
Following the arrival-time view of \Cref{sec:overview-comparisons}, let each block $T\in\cD$ arrive independently with probability $\Delta y_T$ at a uniform time in $[0,\Delta]$, independently of $R$, and let $S_t$ be the union of $B$ with all blocks arriving by time $t$.
Because each block arrives by time $t$ with probability $t\cdot y_T$, we may realize $S=S_t$ for an independent $t\sim\Unif[0,\Delta]$.

Fix any block $T$ with $y_T>0$.
Conditioned on $T$ arriving, the set immediately prior to its arrival has the same distribution as $S^{(-T)}$, obtained by suppressing the arrival of $T$ when generating $S$.
Since $S^{(-T)}\subseteq S$ and $S^{(-T)}\cup T=S\cup T$ even when blocks overlap, suppressing $T$ can only increase the probability that adding $T$ triggers a crossing:
\[
    \Prob[T\text{ causes a crossing on arrival}\mid B]
    =\Delta y_T\Prob[f(S^{(-T)})\le f(R)<f(S^{(-T)}\cup T)\mid B]
    \ge y_Tp_{B,T}.
\]
When $y_T=0$, both sides vanish.
Because $S_0=B\subseteq R$ almost surely, monotonicity gives $f(S_0)\le f(R)$ almost surely, and the continuous arrival times are almost surely distinct.
As blocks arrive, the nondecreasing sequence $f(S_t)$ therefore crosses $f(R)$ at exactly one arrival if $f(S_\Delta)>f(R)$ and at none otherwise, so summing over all blocks yields
\begin{equation}
    \bp_B\cdot\by\le\Prob[f(S_\Delta)>f(R)\mid B]\le 1.
    \label{eq:cond-outgoing}
\end{equation}
Averaging over $B$ proves \Cref{lem:comp-ineq}(a) for any monotone objective $f$.

\paragraph{The length of the interval.}
For \Cref{lem:comp-ineq}(b), assume \Cref{assump:small-singleton}, rescale $f$ so that $V=1$, and write $r:=1-F(\bx)>1/e$.

Recall the idealized example from \Cref{sec:overview-blocks}, where the $K$ elements of a group contribute equally with fixed total contribution $a>0$.
Whenever $f(S)\le f(R)$, the probability that a uniformly random prefix triggers a crossing is at least the normalized overlap of the two intervals of length $a$ starting at $f(S)$ and $f(R)$, and by symmetry restricting to $f(S)\le f(R)$ loses at most a factor of $2$.
If an interval of length $W$ contains $f(S)$ with probability at least $1-\Delta$ given $B$, giving the prefixes total weight $2K/(K+1)$ yields a total score of at least
\[
    \Delta\,\frac{K}{K+1}\,
    \E\left[\left(1-\frac{|f(S)-f(R)|}{a}\right)_+\;\middle|\; B\right]
    \;\ge\;\Delta\,\frac{K}{K+1}\,(1-\Delta)^2\,\frac{a}{W+a},
\]
obtained by integrating the squared coverage probability over the interval extended by $a$ to the right and applying Cauchy--Schwarz (see \Cref{sec:widths}).

To make $W$ as small as possible, we use $B\subseteq S\subseteq S_\Delta$ and choose $W$ slightly larger than $D_B:=\E[f(S_\Delta)-f(B)\mid B]$.
By submodularity,
\begin{equation}
    \E_B[D_B]\le\Delta\sum_{T\in\cD}y_T\,\E_B[f(T\mid B)]
    \le\Delta\sum_{T\in\cD}y_T\sum_{e\in T}u_e(\bx)
    =\Delta\,\bu(\bx)\cdot A\by.
    \label{eq:expected-DB}
\end{equation}
To control deviations of both $f(B)$ and $f(S_\Delta)-f(B)$ above their means, we use a standard submodular variance bound (see, e.g., Feldman and Vondr\'ak~\cite{FV16}).

\begin{lemma}[Submodular Variance Bound]
\label{lem:submod-var}
Let $g$ be normalized, monotone, and submodular with $g(\{j\})\le a$ for every $j$.
If $X$ includes each element independently, then $\Var(g(X))\le a\,\E[g(X)]$.
\end{lemma}

\begin{proof}
Let $Z:=g(X)$, $X_{-j}:=X\setminus\{j\}$, and $Z_{-j}:=g(X_{-j})$.
Because $Z_{-j}$ is determined by $X_{-j}$, we have $\Var(Z\mid X_{-j})\le\E[(Z-Z_{-j})^2\mid X_{-j}]$, so the Efron--Stein inequality gives
\[
    \Var(Z)\le\sum_j\E\bigl[\Var(Z\mid X_{-j})\bigr]\le\sum_j\E\bigl[(Z-Z_{-j})^2\bigr].
\]
By submodularity, $0\le Z-Z_{-j}\le a$, and adding the elements of $X$ in any order shows that $\sum_j(Z-Z_{-j})\le Z$ because each element contributes at least as much as it does when added last.
Hence $\sum_j(Z-Z_{-j})^2\le aZ$, proving the lemma.
\end{proof}

Call a background $B$ {\em good} if $f(B)\le F(\bx)+\Delta$, in which case $f(O\mid B)\ge 1-f(B)\ge r-\Delta$.
By \Cref{lem:submod-var} and Chebyshev's inequality, $\Prob[B\text{ is not good}]\le\nu F(\bx)/\Delta^2\le\Delta$.
For a fixed $B$, the blocks arriving by time $\Delta$ are sampled independently, each contributes at most $K\nu$, and their union gain is normalized, monotone, and submodular in the chosen blocks.
Applying \Cref{lem:submod-var} therefore gives, whenever $D_B\le 2\Delta$,
\begin{equation}
    \Prob[f(S)-f(B)>D_B+\Delta^2\mid B]
    \le\Prob[f(S_\Delta)-f(B)>D_B+\Delta^2\mid B]
    \le\frac{K\nu D_B}{\Delta^4}\le\Delta.
    \label{eq:cond-tail}
\end{equation}

\paragraph{The total score of the blocks of $O$.}
Whenever $D_B\le 2\Delta$, \eqref{eq:cond-tail} lets us take $W=D_B+\Delta^2$, and since $a\le K\nu\le\Delta^2$, we obtain the common denominator $D_B+2\Delta^2$.
For a good background $B$, we have $f(O\mid B)\ge r-\Delta$, although individual contributions may be unequal and may shrink when passing from $B$ to $S$.
In \Cref{sec:block-mixture,sec:widths}, we construct a single fixed block mixture on $O$ to establish the following conditional bound.

\begin{lemma}[Conditional Crossing Bound]
\label{lem:cond-crossing}
Suppose that \Cref{assump:small-singleton} holds and $f(O)=1$.
There exists a single vector $\ystar\in[0,1]^{\cD}$ with $A\ystar=\1_O$, depending only on $f$, $O$, and $K$, such that for every $\bx\in[0,1]^E$ with $r:=1-F(\bx)>1/e$, every $\by\in[0,1]^{\cD}$, and every background $B$ satisfying $f(B)\le F(\bx)+\Delta$ and $D_B\le 2\Delta$,
\begin{equation}
    \bp_B\cdot\ystar\ge\frac{\Delta(r-517\Delta)}{D_B+2\Delta^2}.
    \label{eq:cond-crossing}
\end{equation}
\end{lemma}

\begin{proof}[Proof of \Cref{lem:comp-ineq}(b) assuming \Cref{lem:cond-crossing}]
Fix $0<\beta\le 1$.
By~\eqref{eq:expected-DB}, it suffices to lower bound $\E_B[D_B/\Delta+\beta^2 r\,\bp_B\cdot\ystar]$.
For every good background $B$ with $D_B\le 2\Delta$, the arithmetic--geometric mean inequality and~\eqref{eq:cond-crossing} give
\[
    \frac{D_B}{\Delta}+2\Delta+\beta^2r\,\bp_B\cdot\ystar
    \ge 2\beta\sqrt{r(r-517\Delta)}
    \ge 2\beta(r-517\Delta),
\]
where $r>1/e>517\Delta$ by \Cref{app:params}.
When $D_B>2\Delta$, the left-hand side already exceeds $2$ while the right-hand side is at most $2$, so the bound holds for every good $B$.

Because the left-hand side is nonnegative, $B$ is good with probability at least $1-\Delta$, and $\ystar$ does not depend on $B$, averaging over $B$ and substituting~\eqref{eq:expected-DB} yields
\[
    \bu(\bx)\cdot A\by+\beta^2r\,\bp(\bx,\by)\cdot\ystar
    \ge 2\beta(r-517\Delta)(1-\Delta)-2\Delta
    \ge 2\beta r-1038\Delta.
\]
Dividing by $r>1/3$ and using $\bw(\bx)=\bu(\bx)/r$ together with $3\cdot 1038\le 3200$ completes the proof.
\end{proof}

\subsection{A Single Fixed Block Mixture and Triangular Kernels}
\label{sec:block-mixture}

In the idealized example of \Cref{sec:overview-blocks}, all $K$ elements of a group contributed equally at $S$.
For a general submodular function, elements with equal marginal gains at $B$ may have very different gains at $S$, and because $\ystar$ must be fixed across all rounds, the groups must be chosen before $B$ is drawn.
We therefore group the elements of $O$ according to their baseline contributions to $f(O)$: we show that random prefixes still yield a triangular lower bound for unequal contributions while losing area at most the largest baseline contribution in each group, so grouping elements of similar baseline size keeps the total area loss small.

\paragraph{The contributions of the elements of $O$.}
Fix an arbitrary ordering $o_1,\ldots,o_k$ of $O$ and set $O_j:=\{o_1,\ldots,o_j\}$ (with $O_0=\emptyset$).
For any $H\subseteq E$, define
\[
    b_j:=f(o_j\mid O_{j-1})
    \qquad\text{and}\qquad
    b_j(H):=f(o_j\mid H\cup O_{j-1}),
\]
so that $\sum_j b_j=1$ and $0\le b_j(H)\le b_j\le\nu$.
Inserting the elements of any $T\subseteq O$ into $H$ in this fixed order ensures that each element sees only a subset of its predecessors in $O$, yielding
\begin{equation}
    f(T\mid H)\ge\sum_{o_j\in T}b_j(H)
    \qquad\text{and}\qquad
    \sum_{j=1}^k b_j(H)=f(O\mid H)\ge 1-f(H).
    \label{eq:bj-lower}
\end{equation}
Furthermore, for any $H\subseteq H'$, monotonicity bounds the {\em total} shrinkage across all contributions:
\begin{equation}
    \sum_{j=1}^k\bigl(b_j(H)-b_j(H')\bigr)
    =f(O\mid H)-f(O\mid H')\le f(H')-f(H).
    \label{eq:bj-loss}
\end{equation}

\paragraph{Choosing the blocks and their weights.}
Sort the elements of $O$ in nonincreasing order of $b_j$ (breaking ties by the original order) and partition the sorted list into consecutive full groups of size $K$, possibly leaving fewer than $K$ leftover elements at the end.
This sorted order is used solely to form the groups, while the predecessors $O_{j-1}$ defining $b_j(H)$ remain unchanged.

For each full group $G$, consider a uniformly random permutation of $G$ and a nonempty prefix of uniformly random length in $\{1,\ldots,K\}$.
Since each element belongs to this prefix with probability $(K+1)/(2K)$, scaling the prefix distribution by $2K/(K+1)$ defines
\begin{equation}
    y_T^\star:=\frac{2}{(K+1)\binom{K}{|T|}}
    \qquad(\emptyset\ne T\subseteq G).
    \label{eq:ystar-def}
\end{equation}
Assigning weight $1$ to the singleton block of each leftover element and $0$ to all remaining blocks produces a fixed vector $\ystar\in[0,1]^{\cD}$ satisfying $A\ystar=\1_O$, so at any prices $\blambda$ these blocks cost exactly $\blambda\cdot\1_O$.

\paragraph{The score of a random prefix.}
For each full group $G$, define
\[
    a_G(H):=\sum_{o_j\in G} b_j(H)
    \qquad\text{and}\qquad
    B_G:=\max_{o_j\in G} b_j.
\]
In the lower bound below we sum only over full groups with $B_G>0$, leaving $\ystar$ unchanged.
For a fixed $H$ with $a:=a_G(H)$, if all $K$ contributions were equal to $a/K>0$, then for every $h\ge 0$ the total weight of prefixes with marginal gain exceeding $h$ would be at least
\[
    \frac{2K}{K+1}\left(1-\frac{h}{a}\right)_+=\frac{2(a-h)_+}{a+a/K}.
\]
The next lemma shows that for arbitrary unequal contributions, replacing $a/K$ in the denominator by the upper bound $B_G$ suffices.

\begin{lemma}[Random Prefix Triangular Lower Bound]
\label{lem:triangle-prefix}
For every full group $G$ with $B_G>0$, every $H\subseteq E$, and every $h\ge 0$,
\[
    \sum_{\emptyset\ne T\subseteq G}y_T^\star\,\1\{f(T\mid H)>h\}
    \ge\frac{2(a_G(H)-h)_+}{a_G(H)+B_G}.
\]
\end{lemma}

\begin{proof}
Adjoin a dummy element of weight $B_G$ to $G$, assign each $o_j\in G$ weight $b_j(H)$, draw a uniformly random permutation of these $K+1$ elements, and take the prefix preceding the dummy element.
Laying out intervals of these lengths consecutively in permutation order along $[0,a+B_G]$ (where $a:=a_G(H)$), the prefix weight strictly exceeds $h$ if and only if the right endpoint of the dummy interval strictly exceeds $h+B_G$.

Because $B_G\ge b_j(H)$ for every $o_j\in G$, the dummy interval is at least as likely as any other interval to end strictly after $h+B_G$.
Indeed, pairing any permutation with the one obtained by swapping the dummy element and a fixed element $o_j\in G$ leaves the right endpoint of the later position unchanged, while placing the longer interval in the earlier position yields a right endpoint at least as large as placing the shorter interval there.

Writing $p$ for the probability that the dummy interval ends after $h+B_G$, the expected total length of all intervals ending after $h+B_G$ is at most $(a+B_G)p$.
On every permutation, however, those intervals cover the entire subinterval $(h+B_G,a+B_G]$, which has length $(a-h)_+$, and therefore $(a+B_G)p\ge(a-h)_+$.
The prefix length preceding the dummy element is uniform in $\{0,\ldots,K\}$, and conditioned on its length the prefix is a uniform subset of $G$ of that size.
Since the empty prefix has weight $0\le h$, conditioning on a nonempty prefix multiplies the probability by $(K+1)/K$.
Multiplying by $2K/(K+1)$ and applying~\eqref{eq:bj-lower} yields the lemma.
\end{proof}

\paragraph{Summing over the groups.}
To apply the interval-overlap argument of \Cref{sec:cond-bg}, we normalize each triangle to unit area by setting
\[
    k_a(h):=\frac{2(a-h)_+}{a^2}\,\1\{h\ge 0\},
    \qquad M_G(a):=\frac{a^2}{a+B_G}
    \qquad (a>0),
\]
with $k_0\equiv 0$ and $M_G(0)=0$.
For $h\ge 0$, the bound in \Cref{lem:triangle-prefix} equals $M_G(a)k_a(h)$ at $a=a_G(H)$.
Thus each group has triangular mass $M_G(a)$ and incurs an area loss $a-M_G(a)\le B_G$ relative to its contribution $a$.
Because the elements were sorted in nonincreasing order of $b_j$ before grouping, $B_G$ in the first group is at most $\nu$, while $B_G$ in each subsequent group is at most the average of $b_j$ in the preceding group, giving $\sum_G B_G\le\nu+1/K$.
Since the leftover elements contribute at most $K\nu$, \eqref{eq:bj-lower} and \Cref{app:params} yield
\begin{equation}
    \sum_G M_G\bigl(a_G(H)\bigr)
    \ge 1-f(H)-2\Delta,
    \qquad a_G(H)\le K\nu.
    \label{eq:mass-sum}
\end{equation}
Moreover, $M_G'(a)=1-B_G^2/(a+B_G)^2\in[0,1]$, so $M_G$ is nondecreasing and $1$-Lipschitz, meaning the coefficients $M_G(a_G(H))$ decrease by at most as much as the widths when passing from $B$ to $S$.

\subsection{Bounding the Loss When the Widths Decrease}
\label{sec:widths}

We now prove \Cref{lem:cond-crossing}, beginning with the fixed-width kernel estimate before handling source-dependent shrinkage from $B$ to $S$.

\paragraph{A fixed width.}
Let $\mu$ be a finite positive measure of mass $m_0$ supported on an interval of length $W$.
For any fixed width $a>0$, we claim that
\begin{equation}
    \iint k_a(z-v)\,d\mu(z)\,d\mu(v)\ge\frac{m_0^2}{W+a}.
    \label{eq:fixed-width-cs}
\end{equation}
As in \Cref{sec:overview-blocks}, define the convolved density $g(t):=\mu([t-a,t])/a$, so that $ag(t)$ measures the mass of starting points whose intervals $[v,v+a]$ cover $t$.
Since $\int g(t)\,dt=m_0$ and $g$ is supported on an interval of length $W+a$, Cauchy--Schwarz yields
\[
    \frac{m_0^2}{W+a}\le\int g(t)^2\,dt
    =\iint\frac{(a-|z-v|)_+}{a^2}\,d\mu(z)\,d\mu(v)
    \le\iint k_a(z-v)\,d\mu(z)\,d\mu(v).
\]
Here the equality integrates the overlap length of $[v,v+a]$ and $[z,z+a]$.
For the final inequality, the two double integrals agree off the diagonal ($z\ne v$) by symmetry, while on the diagonal ($z=v$) we have $k_a(0)=2/a$, twice the symmetric integrand, reflecting that ties count toward a crossing whenever the marginal gain is positive.
Discrete atoms and ties therefore never weaken~\eqref{eq:fixed-width-cs}.

\begin{proofof}{\cref{lem:cond-crossing}}
Fix a good background $B$ with $D_B\le 2\Delta$, and write $v:=f(S)-f(B)$ and $z:=f(R)-f(B)$.
Restricting to samples in $[0,W]$ with $W:=D_B+\Delta^2\le 3\Delta$, let $\sigma$ be the unnormalized distribution of $S$ given $B$ restricted to $v\le W$, and let $\mu$ be the pushforward measure of $v$ under $\sigma$.
By~\eqref{eq:cond-tail}, both measures have total mass $m_0\ge 1-\Delta$, and because $S$ and $R$ are i.i.d.\ given $B$, the same measure $\mu$ governs $z$.

For each full group $G$, set $a_G:=a_G(B)$ and $a'_G:=a_G(S)$.
By~\eqref{eq:bj-loss}, every retained source $S$ satisfies
\begin{equation}
    0\le a'_G\le a_G
    \qquad\text{and}\qquad
    \sum_G(a_G-a'_G)\le v\le 3\Delta.
    \label{eq:width-shrink}
\end{equation}
Ignoring groups with $a_G=0$ and noting that a block $T$ causes a crossing if and only if $0\le z-v<f(T\mid S)$, applying \Cref{lem:triangle-prefix} at $H=S$ yields
\begin{equation}
    \frac{\bp_B\cdot\ystar}{\Delta}
    \ge\iint\sum_G M_G(a'_G)k_{a'_G}(z-v)\,d\mu(z)\,d\sigma(S).
    \label{eq:double-int-lower}
\end{equation}

\paragraph{Setting aside the groups with the smallest contributions.}
If each $a'_G$ in~\eqref{eq:double-int-lower} could be replaced by its fixed baseline width $a_G$, \eqref{eq:fixed-width-cs} would apply directly to every group.
However, even slight shrinkage can eliminate the entire lower-bound contribution of a narrow group.
Because a triangle of width $a_G$ is supported on $0\le z-v<a_G$, narrow groups lose weight only on closely spaced pairs $(v,z)$.
As outlined in \Cref{sec:overview-blocks}, we therefore reserve the narrowest groups and use their crossings on close pairs to absorb the width-replacement loss on the remaining groups.

Since $B$ is good, \eqref{eq:mass-sum} gives
\[
    \sum_G M_G(a_G)\ge 1-f(B)-2\Delta\ge r-3\Delta>512\Delta.
\]
Ordering groups by nondecreasing $a_G$, we assign each group a fixed reservation weight $\rho_G\in[0,1]$ summing to $\sum_G\rho_G M_G(a_G)=512\Delta$: we set $\rho_G=1$ on a prefix of the narrowest groups, $\rho_G=0$ on all wider groups, and split at most one boundary group with a fixed fraction $\rho_{G_0}\in(0,1]$.
Let $\ell$ be the largest width among groups with $\rho_G>0$.
This split depends only on $B$ and not on $S$, preserves the original widths $a_G,a'_G$ on both parts while partitioning each coefficient into $\rho_G M_G(a'_G)$ and $(1-\rho_G)M_G(a'_G)$, and leaves $\ystar$ in~\eqref{eq:ystar-def} untouched.

Partition $\R$ into half-open cells $C_j:=[j\ell,(j+1)\ell)$ ($j\in\Z$), write $m_j:=\mu(C_j)$, and define $Q:=\frac{1}{\ell}\sum_j m_j^2$.
Since $\ell Q$ is the measure of pairs $(v,z)$ falling in the same cell, $Q$ simultaneously controls both the replacement loss on the nonreserved part and the contribution of the reserved part.

\paragraph{The loss on the remaining groups.}
For any group with $1-\rho_G>0$, put $a:=a_G\ge\ell$ and $a':=a'_G\le a$.
Since decreasing the width also decreases the denominator in \Cref{lem:triangle-prefix}, for every $h\ge 0$ we have
\[
    \frac{2(a-h)_+}{a+B_G}-\frac{2(a'-h)_+}{a'+B_G}
    \le\frac{2\bigl((a-h)_+-(a'-h)_+\bigr)}{a+B_G}
    \le\frac{2(a-a')}{a}\,\1\{h\le a\}.
\]
Setting $h=z-v$ and integrating over $z\ge v$, the replacement loss for this group at source $S$ is at most $2(1-\rho_G)(a-a')\mu([v,v+a])/a$.
Summing over all groups using $\sum_G(1-\rho_G)(a_G-a'_G)\le\sum_G(a_G-a'_G)\le 3\Delta$ from~\eqref{eq:width-shrink}, and then integrating over $S$, bounds the total replacement loss by
\[
    6\Delta\int\sup_{s\ge\ell}\frac{\mu([v,v+s])}{s}\,d\mu(v)
    \le 36\Delta Q,
\]
where the inequality invokes \Cref{lem:maximal-bound} below.

\paragraph{The contribution of the groups we set aside.}
By~\eqref{eq:width-shrink} and the $1$-Lipschitz property of $M_G$, the reserved coefficients at every retained source $S$ still satisfy $\sum_G\rho_G M_G(a'_G)\ge\sum_G\rho_G M_G(a_G)-\sum_G\rho_G(a_G-a'_G)\ge 512\Delta-3\Delta=509\Delta$, with every group having $\rho_G>0$ obeying $a'_G\le a_G\le\ell$.
By \Cref{lem:simultaneous-small} below, each cell $C_j$ of positive mass contains a subset of mass at least $m_j/2$ on which
\[
    \int k_s(z-v)\,d\mu(z)\ge\frac{m_j}{6\ell}
    \qquad\text{simultaneously for every }0<s\le\ell.
\]
This uniformity over all $s\in(0,\ell]$ at the same point $v$ is essential because distinct sources $S$ sharing the same value $v$ can induce different shrunk widths $a'_G$.
For every source $S$ whose value $v$ lies in this subset, the bound applies to every group with $\rho_G>0$ and $a'_G>0$, while groups with $a'_G=0$ carry zero coefficient.
The reserved part therefore contributes at least
\[
    \sum_j\frac{m_j}{2}\cdot 509\Delta\cdot\frac{m_j}{6\ell}
    =\frac{509\Delta}{12}\,Q\ge 36\Delta Q
\]
to the right-hand side of~\eqref{eq:double-int-lower}, completely absorbing the replacement loss.

We may therefore evaluate the nonreserved part at its fixed baseline widths $a_G$.
Its baseline coefficients satisfy $\sum_G(1-\rho_G)M_G(a_G)\ge r-3\Delta-512\Delta=r-515\Delta$, and since $a_G\le K\nu\le\Delta^2$, applying~\eqref{eq:fixed-width-cs} to each group yields
\[
    \bp_B\cdot\ystar
    \ge\frac{\Delta(r-515\Delta)(1-\Delta)^2}{W+K\nu}
    \ge\frac{\Delta(r-517\Delta)}{D_B+2\Delta^2},
\]
using $r\le 1$ and $W=D_B+\Delta^2$ in the final step.
\end{proofof}

\subsection{Two Elementary Measure Estimates}
\label{sec:measure-estimates}

We conclude the section by proving the two real-analytic estimates invoked in \Cref{sec:widths}.
Recall that $\mu$ is a finite positive measure with finite support on $\R$, $C_j=[j\ell,(j+1)\ell)$, $m_j=\mu(C_j)$, and $Q=\sum_j m_j^2/\ell$.
For widths $s\ge\ell$, we upper bound the average maximal right-sided density, while for widths $s\le\ell$, we establish a lower bound holding simultaneously for all small widths on half the mass of each cell.

\begin{lemma}[Discrete Maximal Bound]
\label{lem:maximal-bound}
For every $\ell>0$ and every finite positive measure $\mu$ of finite support on $\R$,
\[
    \int\sup_{s\ge\ell}\frac{\mu([v,v+s])}{s}\,d\mu(v)\le 6Q.
\]
\end{lemma}

\begin{proof}
Assume $\mu\ne 0$, and restrict attention to the contiguous block of cell indices from the leftmost to the rightmost cell of positive mass.
For each such index $j$, define the forward discrete maximal function
\[
    M_j:=\max_{k\ge 1}\frac1k\sum_{h=0}^{k-1}m_{j+h}.
\]
For any $v\in C_j$ and $s\ge\ell$, the interval $[v,v+s]$ intersects at most $\lceil s/\ell\rceil+1\le 3s/\ell$ consecutive cells starting at $C_j$, so $\mu([v,v+s])/s\le 3M_j/\ell$.
It therefore suffices to prove that $\sum_j m_jM_j\le 2\sum_j m_j^2$.

Fix any threshold $t>0$ and let $J_t:=\{j:M_j>t\}$.
Starting at the smallest index in $J_t$, select the shortest forward block of consecutive cells whose average mass strictly exceeds $t$.
This block cannot extend past the rightmost cell of positive mass, since dropping trailing zero-mass cells would yield a strictly shorter block with higher average.
Likewise, every nonempty suffix of the block must have average mass exceeding $t$, since removing a suffix with average at most $t$ would leave a strictly shorter prefix exceeding $t$.
Every index in the block therefore lies in $J_t$.
Repeating greedily from the next uncovered index partitions $J_t$ into disjoint blocks of average mass exceeding $t$, whence $t|J_t|\le\sum_{j\in J_t}m_j$.
Multiplying by $2$ and integrating over $t\in(0,\infty)$ yields
\[
    \sum_j M_j^2
    =\int_0^\infty 2t|J_t|\,dt
    \le 2\int_0^\infty\sum_{j\in J_t}m_j\,dt
    =2\sum_j m_j\int_0^{M_j}dt
    =2\sum_j m_jM_j.
\]
Applying Cauchy--Schwarz, $(\sum_j m_jM_j)^2\le(\sum_j m_j^2)(\sum_j M_j^2)$, yields $\sum_j m_jM_j\le 2\sum_j m_j^2$ and completes the proof.
\end{proof}

\begin{lemma}[Simultaneous Small-Triangle Lower Bound]
\label{lem:simultaneous-small}
For every $j$ with $m_j>0$, there exists a subset of $C_j$ of $\mu$-mass at least $m_j/2$ such that for every $v$ in this subset and simultaneously for every $0<s\le\ell$,
\[
    \int k_s(z-v)\,d\mu(z)\ge\frac{m_j}{6\ell}.
\]
\end{lemma}

\begin{proof}
Let $\mu_j$ be the restriction of $\mu$ to $C_j$ and put $t:=m_j/(6\ell)$.
Because $k_s(h)\ge 1/s$ for $0\le h\le s/2$, it suffices to show that outside a set of $\mu_j$-mass at most $m_j/2$,
\[
    \mu_j([v,v+s/2])\ge ts\qquad\text{for every }0<s\le\ell.
\]
For each atom $v$ violating this condition, pick one witness $s\in(0,\ell]$ and associate the interval $[v,v+s/2]$ with $v$, which then has $\mu_j$-mass strictly less than $2t$ times its length.
Scanning from left to right, repeatedly keep the interval of the leftmost uncovered violating atom and skip all violating atoms it covers.
The retained intervals are pairwise disjoint, cover all violating atoms, and lie inside $[j\ell,(j+1)\ell+\ell/2]$, giving total length at most $3\ell/2$.
Consequently, the violating atoms have total $\mu_j$-mass at most $2t\cdot(3\ell/2)=m_j/2$, proving the lemma.
\end{proof}

This completes the proof of \Cref{lem:cond-crossing} and hence of \Cref{lem:comp-ineq}, establishing that a single fixed comparator $\alpha\ystar$ suffices in~\eqref{eq:main-comp-ineq} across all rounds of \Cref{sec:two-updates}.

%% file: 60-seeds.tex
\Needspace{10\baselineskip}
\section{Handling Large Singletons via Partial Enumeration}
\label{sec:seeds}

We now remove \Cref{assump:small-singleton} and prove \Cref{thm:fractional} for arbitrary monotone submodular objectives.
As outlined in \Cref{sec:overview-roadmap}, we guess a short prefix $C$ of a greedy ordering of $O$ and run the comparison experiment on the marginal gains relative to $C$.
The difficulty is that even when $C$ is known to be feasible, the single global $\alpha$-approximate additive oracle~\eqref{eq:additive-oracle} does not in general allow us to optimize over the contracted face of $P$ on which $x_e=1$ for every $e\in C$.
Indeed, for $\alpha<1$, upweighting $C$ lets an approximate oracle satisfy its guarantee on $C$ alone while ignoring the remaining elements, and when we scale to $bP$ with $b<1$ in \Cref{sec:rounding}, no point in $bP$ satisfies $x_e=1$ on a nonempty seed $C$.

To avoid contraction altogether, we add a fixed demand for the elements of $C$ directly into the price update and show that for the correct guess, the resulting sequence of feasible directions simultaneously supplies $C$ and makes continuous greedy progress on the residual instance, yielding the list guarantee (\Cref{sec:seed-trials}).
Finally, when $\alpha=1$, we show how to select a single point from the list using only comparisons (\Cref{sec:quantile}).

\subsection{The Seed-Enumeration Algorithm and List Guarantee}
\label{sec:seed-trials}

A \emph{trial} consists of a \emph{seed} $C\subseteq E$ and a disjoint residual universe $U\subseteq E\setminus C$.
Define the residual objective $f_C(S):=f(C\cup S)-f(C)$ for $S\subseteq U$ and let $F_C$ denote its multilinear extension on $[0,1]^U$.
The function $f_C$ is normalized, monotone, and submodular, and every comparison of $f_C$ reduces to adjoining $C$ to both queried sets.

\paragraph{Choosing the seed and the remaining elements.}
Following Sviridenko's partial enumeration framework~\cite{Svi04}, recall that $f(\emptyset)=0$ and $V=f(O)>0$, and set $q:=4K^6=1/(\nu\Delta)$, where $K,\Delta,\nu$ are given by \Cref{assump:small-singleton} and \Cref{app:params}.
If $|O|\le q$, we want $C=O$ and $U=\emptyset$.
Otherwise, order the elements of $O$ greedily by repeatedly choosing a remaining element of largest marginal gain, breaking ties in a fixed order.
Let $C$ be the first $q$ elements, let $z$ be the $(q+1)$st element, and set
\[
    U:=\{e\in E\setminus C:f(C\cup\{e\})\le f(C\cup\{z\})\}.
\]
Knowing only $C$ and $z$, we can thus discard all elements outside $C$ whose marginal gain at $C$ exceeds $f(z\mid C)$ while retaining every element of $O\setminus C$.

In either case, define $O':=O\setminus C$ and $W:=f_C(O')=V-f(C)$.
Whenever $W<\Delta V$, the seed alone already captures nearly all of $V$.
Otherwise, $|O|>q$, and by greedy selection and submodularity each of the first $q$ greedy marginal gains is at least $f(z\mid C)$.
Including $f(z\mid C)$ itself gives $(q+1)f(z\mid C)\le f(C\cup\{z\})\le f(O)=V$, so every $e\in U$ satisfies
\[
    f_C(\{e\})\le f(z\mid C)\le\frac{V}{q+1}\le\nu\Delta V\le\nu W.
\]
This verifies \Cref{assump:small-singleton} for $f_C$ with comparator $O'$ on $U$, recalling that \Cref{lem:comp-ineq} does not require $O'$ to maximize $f_C$ over $U$.

\begin{algorithm}[t]
\caption{Constructing a list of fractional points using the global additive oracle}
\label{alg:list}
\begin{algorithmic}[1]
  \Require Arbitrary-set comparisons of $f$, additive oracle~\eqref{eq:additive-oracle}, $\alpha\in(0,1]$, $\eps\in(0,1/8]$.
  \Ensure A list $\cX$ of points in $P$, each with its directions.
  \State Choose $K,N,\eta$ as in \Cref{app:params} for $E$ and set $q\gets 4K^6$, $\cX\gets\emptyset$.
  \State $\mathcal{T}\gets\{(C,\emptyset):C\subseteq E,\ |C|\le q\}$.
  \For{each $C\subseteq E$ with $|C|=q$ and each $z\in E\setminus C$}
    \State $U\gets\{e\in E\setminus C:f(C\cup\{e\})\le f(C\cup\{z\})\}$.
    \State $\mathcal{T}\gets\mathcal{T}\cup\{(C,U)\}$.
  \EndFor
  \For{each trial $(C,U)\in\mathcal{T}$}
    \State Run \Cref{alg:cg} with the parameters for $E$ and the following changes.
    \Statex \hspace*{2.2em}(a) Restrict the probe to $\cD_U$ and use $A_U$ in both updates.
    \Statex \hspace*{3.7em}In round $i$, use $B\sim R_{\bx_i|_U}$ to generate the scores for $f_C$.
    \Statex \hspace*{3.7em}Add $C$ to both sets in each comparison. If $U=\emptyset$, skip sampling.
    \Statex \hspace*{2.2em}(b) Use the price update
    \[
        \blambda_{i+1}\gets\Pi_{[0,K]^E}\bigl(\blambda_i+\eta(A_U\by_i+\alpha\1_C-\bv_i)\bigr).
    \]
    \State Append $\bx_N$ and $(\bv_0,\ldots,\bv_{N-1})$ to $\cX$.
  \EndFor
  \State \Return $\cX$.
\end{algorithmic}
\end{algorithm}

\paragraph{Adding the seed to the demand.}
Because $O$ is unknown, \Cref{alg:list} enumerates every seed $C$ of size at most $q$ with $U=\emptyset$, together with every pair $(C,z)$ of a $q$-element seed and threshold element $z\in E\setminus C$ to form the corresponding trial $(C,U)$.
We refer to the trial corresponding to our fixed optimum $O$ as the \emph{designated trial}.
Crucially, the algorithm never needs to identify this trial or determine whether $W\ge\Delta V$.

As in \Cref{lem:two-updates}, each trial restricts the probe to $\cD_U$ while maintaining prices on the full ground set $E$.
Writing $\bx_i|_U$ for the restriction of $\bx_i$ to $U$, sampling $B\sim R_{\bx_i|_U}$ and adjoining $C$ to every compared set ensures that the conditional mean $\bp_i$ equals the comparison score vector for $f_C$ at $(\bx_i|_U,\by_i)$.
When $U=\emptyset$, both probe and score vector are empty and $A_U\by_i=\0$.
For every $e\in C$, we add a fixed demand of $\alpha$ in each round, raising its price whenever $v_{i,e}<\alpha$, while continuing to pass the full price vector $\blambda_i$ to the global additive oracle on $P$.
Every trial therefore outputs a feasible average $\bx_N=\frac{1}{N}\sum_{i=0}^{N-1}\bv_i\in P$, even when $C$ itself is infeasible.

\paragraph{Analysis and the list guarantee.}
Because \Cref{lem:two-updates} holds simultaneously for all low-variation dual test sequences $\{\bh_i\}$ on a single high-probability event, we can test the designated trial's trajectory against two distinct choices of $\{\bh_i\}$ at once: a static high price on under-supplied elements of $C$, and the moving normalized marginal gains on $U$ as in \Cref{prop:terminal}.

\Needspace{8\baselineskip}
\begin{lemma}[Seed-and-Residual Guarantee]
\label{lem:seed-residual}
For the designated trial $(C,U)$ of \Cref{alg:list}, let $W:=V-f(C)$.
With probability at least $1-\eps/8$, the point $\bx_N\in P$ satisfies both of the following properties.
\begin{enumerate}[label=(\alph*),leftmargin=2em,itemsep=1.5pt,topsep=2pt]
  \item $\sum_{e\in C}(\alpha-x_{N,e})_+\le 2\Delta$.
  \item If $W\ge\Delta V$, then $F_C(\bx_N|_U)\ge(1-e^{-\alpha}-\eps/4)W$.
\end{enumerate}
\end{lemma}

\begin{proof}
If $W\ge\Delta V$, then $(f_C,O')$ satisfies \Cref{assump:small-singleton} on $U$ as verified above, so we let $\ystar$ be the fixed block mixture from \Cref{lem:comp-ineq} for $(f_C,O')$ on $U$.
Otherwise, let $\ystar$ place weight $1$ on each singleton block of $O'$ and $0$ elsewhere.
In either case $A_U\ystar=\1_{O'}$, so setting $\bz:=\alpha\ystar$ and $\bd:=\alpha\1_C$ yields
\[
    A_U\bz+\bd=\alpha\1_{O'}+\alpha\1_C=\alpha\1_O.
\]
Hence the global guarantee~\eqref{eq:relaxed-oracle} for $O$ suffices to apply \Cref{lem:two-updates} to the scores of $f_C$.
Condition on the event of \Cref{lem:two-updates} for this fixed $\bz$.

\paragraph{Supplying the seed.}
Define $D:=\{e\in C:x_{N,e}<\alpha\}$ and substitute the constant dual sequence $\bh_i:=K\1_D$ into~\eqref{eq:two-updates-bound}.
Since $A_U\by_i$ vanishes on $C$, the average price of demand minus supply under $\bh_i$ equals $K$ times the total shortfall on $C$, giving
\[
\begin{aligned}
    K\sum_{e\in C}(\alpha-x_{N,e})_+
    &=\frac1N\sum_{i=0}^{N-1}\bh_i\cdot(A_U\by_i+\bd-\bv_i)\\
    &\le 2\Delta+\frac{\alpha}{N}\sum_{i=0}^{N-1}\bp_i\cdot(\by_i-\bz)
    \le 2\Delta+\alpha.
\end{aligned}
\]
Here the last step uses $\bp_i\cdot\bz\ge 0$ and $\bp_i\cdot\by_i\le 1$ from \Cref{lem:comp-ineq}(a), which requires no small-singleton assumption.
Dividing by $K=1/\Delta$ yields $(2\Delta+\alpha)\Delta\le 2\Delta$, proving part~(a).

\paragraph{Progress on the remaining elements.}
Assume $W\ge\Delta V$, so that \Cref{assump:small-singleton} holds for $(f_C,O')$ on $U$.
In particular, $f_C(\{j\})\le\nu W\le W$ for every $j\in U$, and both \Cref{lem:comp-ineq} and~\eqref{eq:main-comp-ineq} apply to $f_C$.
By monotonicity we may suppose $F_C(\bx_i|_U)<(1-e^{-\alpha})W$ for all $i\in\{0,\ldots,N\}$.
Define $\bh_i\in[0,K]^E$ by setting
\[
    h_{i,j}:=\frac{\E_{B\sim R_{\bx_i|_U}}[f_C(j\mid B)]}{W-F_C(\bx_i|_U)}
    \qquad(j\in U)
\]
and $h_{i,j}:=0$ for $j\notin U$.
By the same monotone coupling as in \Cref{prop:terminal}, the numerator is nonincreasing in $[0,W]$ while the denominator stays above $W/e$, so $\bh_i\in[0,K]^E$ and $\sum_{i=0}^{N-2}\|\bh_{i+1}-\bh_i\|_1\le 6n$.

Since $\bh_i$ and $\bd$ have disjoint supports, $\bh_i\cdot\bd=0$, and the seed demand drops out of~\eqref{eq:two-updates-bound}.
Averaging~\eqref{eq:main-comp-ineq} for $f_C$ and applying~\eqref{eq:two-updates-bound} gives
\[
\begin{aligned}
    \alpha-3200\Delta
    &\le\frac1N\sum_{i=0}^{N-1}
    \bigl(\bh_i\cdot A_U\by_i+\alpha\bp_i\cdot(\bz-\by_i)\bigr)\\
    &\le\frac1N\sum_{i=0}^{N-1}\bh_i\cdot\bv_i+2\Delta,
\end{aligned}
\]
which reproduces~\eqref{eq:cumul-progress} on $U$.
Because $\bx_{i+1}|_U-\bx_i|_U=\bv_i|_U/N$, the gap-integration argument of \Cref{prop:terminal} applies verbatim on $U$ and establishes part~(b).
Both parts hold on the same event of probability at least $1-\eps/8$.
\end{proof}

\begin{proofof}{the list guarantee in \cref{thm:fractional}}
Condition on the event of \Cref{lem:seed-residual} for the designated trial $(C,U)$.
By part~(a), every $e\in C$ satisfies $x_{N,e}\ge s:=\max\{0,\alpha-2\Delta\}$, so monotonicity and concavity of $F$ along $\1_C$ give
\[
    \E[f(R_{\bx_N}\cap C)]\ge F(s\1_C)\ge sf(C).
\]
For every $D\subseteq C$ and $J\subseteq U$, submodularity implies $f(J\mid D)\ge f(J\mid C)=f_C(J)$.
Dropping elements outside $C\cup U$ by monotonicity and taking expectations yields
\begin{equation}
    F(\bx_N)\ge sf(C)+F_C(\bx_N|_U).
    \label{eq:seed-decomp}
\end{equation}
If $W\ge\Delta V$, then part~(b) together with $\alpha\ge 1-e^{-\alpha}$ and $2\Delta\le\eps/4$ yields
\[
    F(\bx_N)\ge(\alpha-2\Delta)f(C)+(1-e^{-\alpha}-\eps/4)W
    \ge (1-e^{-\alpha}-\eps/4)V.
\]
If $W<\Delta V$, the seed term alone gives $F(\bx_N)\ge s(1-\Delta)V\ge(\alpha-3\Delta)V\ge(1-e^{-\alpha}-\eps/4)V$.

A single run of \Cref{alg:list} therefore succeeds with probability at least $1-\eps/8$, independently of the number of trials because only the designated trial needs to succeed.
Taking the union of $\lceil\log_2(2/\delta)\rceil$ independent runs raises the success probability to at least $1-\delta/2$, and for fixed $\eps$ the running time is polynomial in the input size and $\log(1/\delta)$ by \Cref{app:complexity}.
\end{proofof}

\subsection{Single-Point Selection with Exact Linear Optimization}
\label{sec:quantile}

We now assume $\alpha=1$.
Selecting a single point from $\cX$ requires comparing the unknown expectations $F(\bx)$ using only random samples, yet a candidate with small $F(\bx)$ can occasionally produce a high-value sample.
The key observation is that when the designated trial succeeds, {\em almost all} samples from its terminal point have high value: \Cref{lem:seed-residual}(a) implies that $R_{\bx^\star}$ misses any element of $C$ with probability at most $2\Delta$, and whenever the residual contribution from $U$ is needed, the small-singleton condition lets \Cref{lem:submod-var} tightly concentrate $f_C(R_{\bx^\star}\cap U)$.

Accordingly, \Cref{alg:quantile} draws $J$ fresh independent samples for each candidate $\bx\in\cX$, sorts them by comparisons, retains a sample $\widehat S_{\bx}$ at a low empirical quantile (rank $\lceil\beta J\rceil$), and outputs the candidate maximizing $f(\widehat S_{\bx})$.
The designated candidate achieves a large value even at this low quantile, whereas any candidate frequently generating low-value samples is exposed at this rank.
In the analysis, we fix a common threshold $L_0$ and bound the lower-tail probability of a fresh sample from the selected point.

\begin{algorithm}[t]
\caption{Single-point selection by a lower empirical quantile}
\label{alg:quantile}
\begin{algorithmic}[1]
  \Require Amplified list $\cX$ for $\alpha=1$, comparisons of $f$, $\eps\in(0,1/8]$, $\delta\in(0,1)$.
  \Ensure A fractional point $\widehat{\bx}\in\cX$.
  \State $\beta\gets\eps/8$, $M\gets|\cX|$, $J\gets\lceil 2\beta^{-2}\lceil\log_2(4M/\delta)\rceil\rceil$.
  \For{each $\bx\in\cX$}
    \State Use comparisons to sort $J$ fresh independent samples from $R_{\bx}$ in nondecreasing order of $f$.
    \State Let $\widehat S_{\bx}$ be the sample at rank $\lceil\beta J\rceil$.
  \EndFor
  \State Use comparisons to find $\widehat{\bx}\in\arg\max_{\bx\in\cX} f(\widehat S_{\bx})$, breaking ties arbitrarily.
  \State \Return $\widehat{\bx}$.
\end{algorithmic}
\end{algorithm}

\begin{proofof}{the single-point guarantee in \cref{thm:fractional}}
With probability at least $1-\delta/2$, the designated trial satisfies \Cref{lem:seed-residual} in at least one run.
Fix such an outcome, let $\bx^\star\in\cX$ be the corresponding terminal point, and define the analysis-only threshold
\[
    a:=1-1/e-\eps/4,\qquad L_0:=(a-\beta)V.
\]

\paragraph{The point from the designated trial.}
By \Cref{lem:seed-residual}(a) and a union bound, $\Prob[C\nsubseteq R_{\bx^\star}]\le\sum_{e\in C}(1-x^\star_e)\le 2\Delta$.
If $W<\Delta V$, then $f(C)>(1-\Delta)V>L_0$, so the event $C\subseteq R_{\bx^\star}$ alone ensures $f(R_{\bx^\star})\ge L_0$.
Otherwise, put $Z:=f_C(R_{\bx^\star}\cap U)$, so $\E[Z]\ge aW$ by \Cref{lem:seed-residual}(b) and $\Var(Z)\le\nu W\E[Z]$ by \Cref{lem:submod-var}.
Since $a\le 1$ and $\E[Z]\ge aW$, we have $(a-\beta)W\le(1-\beta)aW\le(1-\beta)\E[Z]$.
Using $\Var(Z)\le\nu W\E[Z]$, $W/\E[Z]\le 1/a$, and $a\ge 1-1/e-1/32>1/2$ (as $\eps\le 1/8$), Chebyshev's inequality gives
\[
    \Prob[Z<(a-\beta)W]
    \le\Prob\bigl[\E[Z]-Z>\beta\E[Z]\bigr]
    \le\frac{\Var(Z)}{\beta^2\E[Z]^2}
    \le\frac{\nu W}{\beta^2\E[Z]}
    \le\frac{\nu}{a\beta^2}
    \le\frac{2\nu}{\beta^2}.
\]
Whenever $C\subseteq R_{\bx^\star}$ and $Z\ge(a-\beta)W$, monotonicity yields $f(R_{\bx^\star})\ge f(C)+(a-\beta)W\ge L_0$.
In either case, \Cref{app:params} gives
\[
    \Prob[f(R_{\bx^\star})<L_0]\le 2\Delta+\frac{2\nu}{\beta^2}<\frac{\beta}{2}.
\]

\paragraph{The point selected by comparisons.}
For each candidate $\bx\in\cX$, consider the empirical fraction of its $J$ samples with value strictly below $L_0$.
By Hoeffding's inequality~\cite{Hoe63} and a union bound over all $M$ candidates, every empirical fraction stays within $\beta/2$ of its true probability $\Prob[f(R_{\bx})<L_0]$ except with probability at most $2M\exp(-J\beta^2/2)\le\delta/2$.
Conditioned on this event, strictly fewer than $\beta J$ samples of $\bx^\star$ fall below $L_0$, so $f(\widehat S_{\widehat{\bx}})\ge f(\widehat S_{\bx^\star})\ge L_0$.
Because the sample at rank $\lceil\beta J\rceil$ has value at least $L_0$, at most $\lceil\beta J\rceil-1<\beta J$ samples of $\widehat{\bx}$ fall strictly below $L_0$ (even in the presence of ties), so the empirical fraction is less than $\beta$ and hence $\Prob[f(R_{\widehat{\bx}})<L_0]\le\beta+\beta/2<2\beta$ for a fresh sample.
By nonnegativity of $f$,
\[
    F(\widehat{\bx})\ge(1-2\beta)L_0
    =(1-2\beta)(1-1/e-\eps/4-\beta)V\ge(1-1/e-\eps)V.
\]
The two failure probabilities sum to at most $\delta$, completing the proof.
\end{proofof}

Note that when $\alpha<1$, \Cref{lem:seed-residual}(a) guarantees only the lower bound $x_{N,e}\ge\alpha-2\Delta$ for $e\in C$, so the probability that a single sample contains the entire seed can be as small as $(\alpha-2\Delta)_+^{|C|}$.
For integral solutions, however, both rounding frameworks in \Cref{sec:rounding} operate directly on the full list without invoking \Cref{alg:quantile}.

%% file: 70-rounding.tex
\section{Rounding the Fractional Solutions}
\label{sec:rounding}

As outlined in \Cref{sec:overview-roadmap}, we obtain integral solutions by rounding every candidate in our fractional list independently and returning the best resulting feasible set via direct comparisons.
Because the returned set dominates every rounded candidate pointwise, its expected value automatically achieves at least $c$ times the largest multilinear value in the list without ever identifying the maximizing point.

We first establish the general rounding guarantee on $bP$ and its contention resolution corollaries (\Cref{sec:rounding-crs}), then instantiate the pipeline with balanced swap rounding for matroids~\cite{CVZ10} (\Cref{sec:rounding-matroid}), and finally handle a constant number of knapsack constraints and general constraint intersections (\Cref{sec:rounding-apps}).
Throughout this section, $f$, $F$, and $V$ include the original unnormalized baseline $f(\emptyset)$.

\subsection{General List-Rounding Framework and Contention Resolution}
\label{sec:rounding-crs}

Suppose our rounding procedure requires input points in $bP$ for a rational scaling factor $0<b\le 1$.
Simply scaling each candidate in a list on $P$ by $b$ yields $F(b\bx)\ge bF(\bx)$ by concavity along nonnegative directions, giving a factor of $b(1-e^{-\alpha})$ up to $\eps$.
When $b<1$, we obtain a strictly stronger guarantee by scaling each direction by $b$ immediately upon receiving it from the additive oracle: each comparison experiment then samples its background at the current point in $bP$, placing $b$ inside the exponent just as in continuous greedy~\cite{CCPV11} and contention resolution~\cite[Remark~1.7]{CVZ14}.

\Needspace{8\baselineskip}
\begin{proposition}[Scaled Fractional List on $bP$]
\label{prop:scaled-list}
Under~\eqref{eq:additive-oracle}, for every fixed $\eps>0$ and rational $0<b\le 1$, we can construct in polynomial time a list $\cX_b\subseteq bP$ satisfying
\[
    \Prob\!\left[\max_{\bx\in\cX_b}F(\bx)\ge
    \bigl(1-e^{-b\alpha}-\eps/4\bigr)V\right]\ge 1-\frac{\eps}{8},
\]
using only the global additive oracle on $P$ and comparisons of $f$.
\end{proposition}

\begin{proof}
Let $\tilde{\bv}_i\in P$ be the direction returned by the additive oracle at prices $\blambda_i$.
The scaled direction $\bv_i:=b\tilde{\bv}_i\in bP$ satisfies
\[
    \blambda_i\cdot\bv_i\ge b\alpha\,\blambda_i\cdot\1_O,
\]
which is~\eqref{eq:relaxed-oracle} with $b\alpha$ in place of $\alpha$ and is all that \Cref{sec:seed-trials} requires, without needing $\1_O\in bP$.

Run \Cref{alg:list} once with parameter $b\alpha$ in place of $\alpha$, scaling the sampled scores by $b\alpha$ in the probe update and adding $b\alpha\1_C$ to the demand in the price update.
For the designated trial, the fixed block mixture $\ystar$ on $O\setminus C$ satisfies
\[
    A_U(b\alpha\ystar)+b\alpha\1_C=b\alpha\1_O,
\]
as needed in~\eqref{eq:coupling-identity}, and every terminal point is an average of directions in $bP$.
By \Cref{lem:seed-residual} and~\eqref{eq:seed-decomp}, with probability at least $1-\eps/8$ the designated trial outputs $\bx_N\in bP$ satisfying
\[
    F(\bx_N)-f(\emptyset)\ge
    \bigl(1-e^{-b\alpha}-\eps/4\bigr)\bigl(V-f(\emptyset)\bigr).
\]
Since $f(\emptyset)\ge 0$, the proposition follows.
\end{proof}

\begin{algorithm}[htb]
\caption{Rounding a list of fractional solutions}
\label{alg:round-list}
\begin{algorithmic}[1]
  \Require Comparisons of $f$, global additive oracle~\eqref{eq:additive-oracle} with factor $\alpha$, rounding procedure~\eqref{eq:rounding-interface} on $bP$, and $\eps>0$.
  \Ensure A feasible set $I\in\cI$.
  \State Run \Cref{alg:list} with parameter $b\alpha$, multiplying each direction returned by the additive oracle by $b$, to obtain $\cX_b$.
  \For{each $\bx\in\cX_b$}
    \State Round $\bx$ with fresh randomness to obtain $I_{\bx}\in\cI$.
  \EndFor
  \State \Return a set of maximum value among $\{I_{\bx}\}_{\bx\in\cX_b}$, using comparisons.
\end{algorithmic}
\end{algorithm}

\begin{proofof}{\cref{thm:rounding} and \cref{cor:crs}}
Condition on the list $\cX_b$ produced by \Cref{alg:round-list} together with each candidate's direction sequence.
Because the returned set $I$ satisfies $f(I)\ge f(I_{\bx})$ pointwise for every $\bx\in\cX_b$ and each candidate is rounded with fresh randomness, \eqref{eq:rounding-interface} gives
\begin{equation}
    \E[f(I)\mid\cX_b]\ge
    \max_{\bx\in\cX_b}\E[f(I_{\bx})\mid\cX_b]
    \ge c\max_{\bx\in\cX_b}F(\bx).
    \label{eq:list-round-dom}
\end{equation}
Taking expectations and combining \Cref{prop:scaled-list} with nonnegativity of $f$ yields
\[
    \E[f(I)]\ge
    c\Bigl(1-e^{-b\alpha}-\frac{\eps}{4}-\frac{\eps}{8}\Bigr)V
    \ge\bigl[c(1-e^{-b\alpha})-\eps\bigr]V.
\]
Every rounded set lies in $\cI$, and selecting the best one takes $|\cX_b|-1$ comparisons, establishing \Cref{thm:rounding}.

For \Cref{cor:crs}(a), drawing $R\sim R_{\bx}$ and returning $\pi_{\bx}(R)$ satisfies~\eqref{eq:rounding-interface} with factor $c$ by \Cref{prop:cvz}(a).
For \Cref{cor:crs}(b), running all $\ell$ schemes on the {\em same} sample $R\sim R_{\bx}$ with independent internal randomness and outputting the intersection of their sets produces a feasible set because each $\cI_j$ is down-closed, and defines a monotone $(b,\prod_{j=1}^{\ell}c_j)$-balanced CRS by \Cref{prop:cvz}(b).
Neither procedure queries $f$.
\end{proofof}

\subsection{Matroid Constraints via Balanced Swap Rounding}
\label{sec:rounding-matroid}

Let $\cM=(E,\cI)$ be a matroid of rank $k$ with independence polytope $P=\conv\{\1_I:I\in\cI\}$.
For any nonnegative price vector $\blambda_i$, scanning all elements, including zero-price elements, in nonincreasing order of price and greedily adding each element that preserves independence yields a maximum-weight basis $B_i$ by the matroid greedy theorem~\cite{Edm71}, so $\1_{B_i}$ maximizes $\blambda_i\cdot\bv$ over $P$ with $\alpha=1$.

Because \Cref{alg:list} invokes this oracle on the full matroid $\cM$ regardless of whether a guessed seed $C$ is independent, {\em every} candidate in $\cX$ comes with an explicit uniform average of $N$ bases:
\begin{equation}
    \bx_N=\frac1N\sum_{i=0}^{N-1}\1_{B_i},
    \qquad B_i\text{ a basis of }\cM.
    \label{eq:basis-decomp}
\end{equation}
We can therefore apply the swap rounding algorithm of Chekuri, Vondr\'ak, and Zenklusen~\cite[Section~IV]{CVZ10} directly to these bases.
Moreover, because $N$ is a power of two (\Cref{app:params}), merging bases in balanced equal-weight pairs requires only a fair coin toss for each exchange (\Cref{alg:matroid-round}).

\begin{algorithm}[htb]
\caption{Swap rounding the bases returned by matroid greedy}
\label{alg:matroid-round}
\begin{algorithmic}[1]
  \Require Independence oracle for $\cM=(E,\cI)$, comparisons of $f$, and $\eps>0$.
  \Ensure A basis $I$ of $\cM$.
  \State Run \Cref{alg:list} with $\alpha=1$ using weighted matroid greedy on $E$ to obtain $\cX$.
  \For{each $\bx\in\cX$}
    \State Let $\mathcal B$ be the list of $N$ bases in~\eqref{eq:basis-decomp} for $\bx$.
    \While{$|\mathcal B|>1$}
      \State Partition $\mathcal B$ into pairs and initialize an empty list $\mathcal B'$.
      \For{each pair $(D,H)$}
        \While{$D\ne H$}
          \State Pick any $e\in D\setminus H$.
          \State Find $j\in H\setminus D$ with $D-e+j,H-j+e\in\cI$ using independence tests.
          \State Toss a fair coin: set $D\gets D-e+j$ on heads, or $H\gets H-j+e$ on tails.
        \EndWhile
        \State Append one copy of $D$ to $\mathcal B'$.
      \EndFor
      \State $\mathcal B\gets\mathcal B'$.
    \EndWhile
    \State Let $I_{\bx}$ be the remaining basis.
  \EndFor
  \State \Return a basis of maximum value among $\{I_{\bx}\}_{\bx\in\cX}$, using comparisons.
\end{algorithmic}
\end{algorithm}

\Needspace{6\baselineskip}
\begin{proofof}{\cref{thm:matroid}}
Fix a candidate $\bx\in\cX$ and its basis decomposition in \Cref{alg:matroid-round}.
By strong basis exchange~\cite[Lemma~I.2]{CVZ10}, for every $e\in D\setminus H$ there exists $j\in H\setminus D$ such that both $D-e+j$ and $H-j+e$ are bases, and either exchange reduces $|D\setminus H|$ by $1$.
Each of the $N-1$ merges therefore performs at most $k$ exchanges, using at most $2k$ independence tests per exchange and zero comparisons of $f$.

To verify that balanced pairwise merging preserves the swap rounding guarantee~\cite[Theorem~II.1]{CVZ10}, let $\bz$ denote the weighted sum of the incidence vectors of all current bases (initially each of weight $1/N$).
Replacing two identical bases of weight $w$ by one copy of weight $2w$ leaves $\bz$ unchanged and ensures that all bases paired in the next level again share equal weight.
Conditioned on the current bases and the chosen exchange pair $(e,j)$, the two equally likely successor vectors are
\[
    \bz+w(\1_{\{j\}}-\1_{\{e\}})
    \qquad\text{and}\qquad
    \bz-w(\1_{\{j\}}-\1_{\{e\}}),
\]
whose midpoint is $\bz$.
Because $F$ is convex along every exchange direction $\1_{\{j\}}-\1_{\{e\}}$ (\Cref{sec:prelim-directions}), the conditional expectation of $F(\bz)$ is nondecreasing at every step.
Starting from~\eqref{eq:basis-decomp} and terminating at $\1_{I_{\bx}}$ yields $\E[f(I_{\bx})\mid\cX]\ge F(\bx)$ (conditioned also on the decompositions), and applying~\eqref{eq:list-round-dom} and \Cref{prop:scaled-list} with $b=\alpha=c=1$ gives $\E[f(I)]\ge(1-1/e-\eps)V$.
\end{proofof}

\Needspace{10\baselineskip}
\subsection{Knapsack Constraints and Intersections of Constraints}
\label{sec:rounding-apps}

We now instantiate \Cref{cor:crs} for two concrete families of constraints: first achieving a tight $(1-1/e-\eps)$-approximation for any constant number of knapsack constraints (\Cref{cor:apps}), and then obtaining a constant-factor approximation for arbitrary constant-size intersections of matroids, knapsacks, and matchings (\Cref{prop:intersections}).

For any constant number of knapsack constraints, we would like to invoke \Cref{cor:crs}(a) with both $b$ and $c$ close to $1$.
When every item is small relative to each budget, leaving a small slack $1-b$ ensures that independent rounding violates any budget with tiny probability, even conditioned on including a fixed item.
We reduce to this small-item regime via the partial enumeration argument of Kulik, Shachnai, and Tamir~\cite{KST13} and Chekuri, Vondr\'ak, and Zenklusen~\cite[Corollary~4.16]{CVZ14}.

\begin{proofof}{\cref{cor:apps}}
First discard every item whose size exceeds the budget of any knapsack.
Every remaining item then has size zero in any zero-budget knapsack, allowing us to drop all zero-budget constraints (if none remain, return all surviving items).
Otherwise, normalize each remaining budget to $1$, let $\ell$ be the number of remaining knapsacks, let $a_{j,e}\in[0,1]$ be the normalized size of item $e$ in knapsack $j$, and set
\[
    \eps_0:=\frac{\eps}{8},\qquad b:=1-\eps_0,\qquad
    \gamma:=\frac{\eps_0^3}{4\ell},\qquad
    r:=\left\lceil\frac{\ell}{\gamma\eps_0}\right\rceil.
\]

\paragraph{Enumerating a feasible set.}
As in \Cref{sec:seed-trials}, we guess a short greedy prefix of $O$, using the explicitly given item sizes to test feasibility and reserve the space occupied by the guessed set.
Specifically, enumerate every feasible set $S\in\cI$ with $|S|\le r$.
For each such $S$, define the residual budgets $B_j:=1-\sum_{e\in S}a_{j,e}$ and the small residual items
\[
    E_S:=\{e\in E\setminus S:a_{j,e}\le\gamma B_j\text{ for all }j\in[\ell]\}.
\]
Let $f_S(T):=f(S\cup T)-f(S)$ for $T\subseteq E\setminus S$, and apply \Cref{cor:crs}(a) with error parameter $\eps_0$ to $f_S$ on $E_S$ over the residual polytope
\[
    P_S:=\Bigl\{\bx\in[0,1]^{E_S}:\sum_{e\in E_S}a_{j,e}x_e\le B_j
    \text{ for all }j\in[\ell]\Bigr\},
\]
using the contention resolution scheme defined below.
Comparisons of $f_S$ simply adjoin $S$ to both queried sets, and the exact additive oracle on $P_S$ solves a linear program with $|E_S|$ variables and $\ell$ knapsack constraints alongside box bounds.
Let $I_S$ be the resulting feasible residual set (setting $I_S=\emptyset$ if $E_S=\emptyset$), compare all sets $S\cup I_S$, and return a maximizer $I$.

\paragraph{Rounding the small items.}
Given $\bx\in bP_S$ and $R\subseteq E_S$, keep $R\cap\supp(\bx)$ if it satisfies all residual budgets and output $\emptyset$ otherwise.
This scheme is objective-independent and monotone, since adding items can only make budget feasibility harder to maintain.
To verify balance at least $1-\eps_0$, fix $e\in\supp(\bx)$ and condition on $e\in R_{\bx}$.
Every constraint with $B_j=0$ is satisfied automatically by definition of $E_S$.
For each constraint with $B_j>0$, set $w_{j,h}:=a_{j,h}/B_j\le\gamma$ ($h\in E_S$) and define
\[
    X_j:=\sum_{h\in R_{\bx}\setminus\{e\}}w_{j,h}.
\]
Conditioned on $e\in R_{\bx}$, the remaining items are still included independently with their original probabilities, so $\mu_j:=\E[X_j]\le b$ and $\Var(X_j)\le\gamma\mu_j\le\gamma$.
Because $w_{j,e}\le\gamma\le\eps_0/2$, violating knapsack $j$ requires $X_j$ to exceed its mean by at least $\eps_0/2$, so Chebyshev's inequality gives
\[
    \Prob[X_j>1-w_{j,e}]\le\frac{4\gamma}{\eps_0^2}=\frac{\eps_0}{\ell}.
\]
A union bound over the $\ell$ constraints yields conditional survival probability at least $1-\eps_0$.

\paragraph{The value of the discarded items.}
If $|O|\le r$, the enumeration includes $S=O$ and returns an optimal solution by monotonicity.
Otherwise, order $O$ greedily by marginal gain and consider the iteration where $S$ consists of the first $r$ elements.
By diminishing returns, every $e\in O\setminus S$ satisfies
\[
    f(e\mid S)\le\frac{f(S)-f(\emptyset)}{r}\le\frac{V}{r}.
\]
In each knapsack $j$, the items of $O\setminus S$ consume at most $B_j$, so at most $1/\gamma$ of them have size exceeding $\gamma B_j$.
Hence the discarded subset $H:=(O\setminus S)\setminus E_S$ satisfies
\[
    f_S(H)\le\sum_{e\in H}f(e\mid S)\le\frac{\ell V}{\gamma r}\le\eps_0 V.
\]
Consequently, $O':=(O\setminus S)\cap E_S$ is feasible for the residual instance and obeys $f_S(O')\ge V-f(S)-\eps_0 V$ by submodularity.

Invoking \Cref{cor:crs}(a) with $\alpha=1$ and $b=c=1-\eps_0$ gives
\[
    \E[f_S(I_S)]\ge
    \bigl[(1-\eps_0)(1-e^{-(1-\eps_0)})-\eps_0\bigr]f_S(O')
    \ge (1-1/e-3\eps_0)f_S(O'),
\]
where the second inequality uses $e^{-(1-\eps_0)}\le e^{-1}+\eps_0$.
Since $f(I)\ge f(S)+f_S(I_S)$ on every realization,
\[
    \E[f(I)]\ge f(S)+(1-1/e-3\eps_0)\bigl(V-f(S)-\eps_0 V\bigr)
    \ge (1-1/e-4\eps_0)V,
\]
establishing the desired ratio.
For fixed $\ell$ and $\eps$, at most $(n+1)^r$ sets $S$ are enumerated, and each iteration runs in time polynomial in $n$ and the encoding length of the item sizes and budgets.
\end{proofof}

\Needspace{8\baselineskip}
\begin{proposition}[Intersections of Matroids, Knapsacks, and Matchings]
\label{prop:intersections}
For any constant number of constraints drawn from matroids, knapsacks, and matchings in simple graphs, there is a randomized polynomial-time comparison-oracle algorithm achieving a constant-factor approximation.
\end{proposition}

\begin{proof}
We first preprocess the knapsack constraints as in \Cref{cor:apps}: discard every element whose size exceeds the budget of any knapsack, drop all resulting zero-budget knapsacks because every surviving element has size zero in them, normalize each remaining knapsack budget to $1$, and restrict all matroids and matching graphs to the surviving ground set $E'$.
If $E'=\emptyset$ we return $\emptyset$, and if no constraints remain we return $E'$.
This preprocessing preserves every feasible set and the optimum.
For each remaining constraint $j$, let $P_j\subseteq[0,1]^{E'}$ be its standard relaxation: the independence polytope for a matroid accessed via its independence oracle, the fractional packing polytope $\{\bx\in[0,1]^{E'}:\sum_{e\in E'}a_{j,e}x_e\le 1\}$ for a preprocessed knapsack with explicit rational sizes $a_{j,e}\in[0,1]$, and the matching polytope for an explicitly given simple graph.
To invoke \Cref{cor:crs}(b) on $P=\bigcap_j P_j$, it suffices to fix a common rational constant $b\in(0,1/2)$, exhibit a polynomial-time constant-balance monotone CRS for each constraint class, and verify that exact additive optimization over $P$ runs in polynomial time.

\paragraph{Monotone contention resolution schemes.}
For matroids and preprocessed knapsacks, Chekuri, Vondr\'ak, and Zenklusen~\cite[Corollary~4.11 and Lemma~4.15]{CVZ14} give objective-independent monotone schemes with balances $(1-e^{-b})/b$ and $1-2b$, respectively.

For matchings in a simple graph, let $P_j$ be the matching polytope and fix $\bx\in bP_j$, setting $\pi_{\0}(R):=\emptyset$ when $\bx=\0$.
Assign independent uniform priorities in $[0,1]$ to the edges, and retain an edge in $R\cap\supp(\bx)$ whenever its priority is strictly smaller than that of every other incident edge in $R\cap\supp(\bx)$.
This scheme is objective-independent and monotone.
Conditioned on $e\in R_{\bx}$ and its priority $t$, the remaining incident edges at either endpoint of $e$ have total weight at most $b-x_e$, so a competing edge at that endpoint has smaller priority with probability at most $t(b-x_e)$.
Because the two sets of incident edges are disjoint and $b<1/2$, integrating over $t\in[0,1]$ yields conditional survival probability at least
\[
    \int_0^1\bigl(1-t(b-x_e)\bigr)^2\,dt
    =1-(b-x_e)+\frac{(b-x_e)^2}{3}
    =1-b+\frac{b^2}{3}+x_e\Bigl(1-\frac{2b}{3}\Bigr)+\frac{x_e^2}{3}
    \ge 1-b+\frac{b^2}{3}+\frac{x_e}{3}.
\]
For $\bx\ne\0$, rounding priorities up to a dyadic grid of mesh $\delta_g\le\min_{e\in\supp(\bx)}x_e/3$ uses polynomially many random bits and, when both edges are discarded on a tie, replaces the integral by its right-endpoint Riemann sum.
Because the integrand $\phi(t):=(1-t(b-x_e))^2$ is nonincreasing on $[0,1]$ with $\phi(0)-\phi(1)\le 1$, this Riemann sum underestimates the integral by at most $\delta_g(\phi(0)-\phi(1))\le\delta_g\le x_e/3$, preserving balance at least $1-b+b^2/3$.
For bipartite matchings, Bruggmann and Zenklusen~\cite[Theorems~2 and~3]{BZ22} further give an optimal monotone scheme with balance at least $0.4762$ at $b=1$.

\paragraph{Additive optimization over the intersection.}
By the equivalence of separation and optimization~\cite{GLS93}, an exact additive oracle over $P=\bigcap_j P_j$ reduces to polynomial-time separation over each individual polytope $P_j$: for matroids via equivalence and weighted matroid greedy~\cite{Edm71} after discarding negative-weight elements, for preprocessed knapsacks by direct inspection, and for matchings via odd-cut separation~\cite{Edm65,PR82}.
Because each constituent polytope admits a rational inequality description in which every inequality has polynomial encoding length, the union of these descriptions gives the same property for their intersection.
Taking $b=1/4$ with sufficiently small $\eps$ in \Cref{cor:crs}(b) therefore yields a polynomial-time constant-factor approximation.
\end{proof}

%% file: 80-discussion.tex
\Needspace{12\baselineskip}
\section{Discussion}
\label{sec:discussion}

Recall from \Cref{sec:overview-recap} that continuous greedy benchmarks each step's marginal progress against the remaining gap $V-F(\bx)$.
In the value-oracle model, the same analysis applies against any fractional comparator $\bz\in P$~\cite{Von08,CCPV11,CVZ14}: drawing $T\sim R_{\bz}$ independently of $B\sim R_{\bx}$ gives
\[
    \bu(\bx)\cdot\bz
    =\E\Bigl[\sum_{e\in T}f(e\mid B)\Bigr]
    \ge\E[f(T\mid B)]\ge F(\bz)-F(\bx),
\]
allowing a maximizer of $F$ over $P$ to replace $\1_O$.
Even if an element $e$ carries large value while only a small fraction of it is feasible, monotonicity gives $v_e f(\{e\})\le F(\bv)$ for every $\bv\in P$, and because $f(e\mid B)\in[0,f(\{e\})]$, Hoeffding's inequality~\cite{Hoe63} estimates each $u_e(\bx)$ to within $\eps f(\{e\})/n$ in polynomial time with high probability, keeping the total linear error within $\eps\max_{\bz\in P}F(\bz)$ uniformly over all $\bv\in P$.
When value queries return rationals of polynomial bit length, these sample averages can be passed directly to~\eqref{eq:additive-oracle}.

Under a comparison oracle, by contrast, knowing which of two elements has larger value reveals little about the ratio of their values even for an additive objective (\Cref{sec:overview-comparisons}).
When feasibility imposes a trade-off between taking one element in full and another fractionally, the optimal choice can depend on this unidentifiable ratio.
As the following proposition shows, this already prevents any comparison algorithm from guaranteeing $1-1/e$ of the fractional optimum with a single point.

\begin{proposition}[Fractional-Optimum Obstruction]
\label{prop:frac-obstruction}
There exists a down-closed rational polytope $P\subseteq[0,1]^2$ admitting exact linear optimization for which no comparison algorithm, even with unbounded time and queries, can return a single random point $\bx\in P$ satisfying
\[
    \E[F(\bx)]>\frac35\max_{\bz\in P}F(\bz)
\]
for every normalized monotone submodular function $f$ with positive fractional optimum.
\end{proposition}

\begin{proof}
Let $E=\{a,b\}$ and set
\[
    P:=\{(x_a,x_b)\in\R_{\ge 0}^2:x_a+10x_b\le 1\}.
\]
Consider two additive functions $f_1$ and $f_2$ with weight vectors $(1,2)$ and $(1,100)$, respectively.
Both induce the exact same total order on $2^E$, namely $\emptyset<\{a\}<\{b\}<\{a,b\}$, so even after querying every pair of subsets, the algorithm outputs the exact same distribution of $\bx$ on both instances.

For $f_1$, the fractional optimum is attained at $(1,0)$ with value $1$, whereas for $f_2$ it is attained at $(0,1/10)$ with value $10$.
For every $\bx\in P$, the sum of the two approximation ratios satisfies
\[
    \frac{F_1(\bx)}{1}+\frac{F_2(\bx)}{10}
    =\frac{11}{10}x_a+12x_b
    \le\frac65(x_a+10x_b)\le\frac65.
\]
Taking expectations over the common distribution of $\bx$, at least one of the two expected approximation ratios is at most $3/5$.
\end{proof}

Notice that $\{a\}$ is the sole nonempty integral feasible set in this example, so $(1,0)$ is integrally optimal for both $f_1$ and $f_2$, while the two-point list $\{(1,0),(0,1/10)\}$ contains the fractional optimum in both cases.
The obstruction therefore lies specifically in selecting a {\em single} point competitive with the fractional optimum.

\paragraph{AI assistance.}
The authors learned about monotone submodular maximization subject to the matroid constraint under comparison oracles in Oct 2025 and began working on this problem in March 2026, when the last two authors met at the `Complexity \& Algorithms Workshop 2026' in Wuhan, China.
In the early stage of this project, the generative AI was neither intelligent nor helpful, and the authors observed that by randomizing Buchbinder, Feldman, and Garg~\cite{BFG19}'s deterministic algorithm, we could obtain a 0.5008 approximation to the matroid constraint under the comparison oracle.
This is the first result that beats the trivial 1/2 approximation.
After that, the authors began working along this route: randomizing the $1-1/e-\varepsilon$ deterministic algorithm proposed by Buchbinder and Feldman~\cite{BF24det}.
This route also looked promising to the authors because the deterministic algorithm never estimates the multilinear extension.
After more than a dozen refinements with GPT-5.6 and GPT-6, the ratio reached and stuck at 0.5311. 
We began to suspect that this combinatorial route might not reach a $(1-1/e-\eps)$-approximation.

After that, the authors spent several months working on the relax-and-round route with GPT-6 and GPT-6.2, focusing on obtaining a good fractional solution, since classical contention resolution and swap rounding (almost) naturally work for comparison oracles.
At the beginning of this route, the authors aimed to develop new extensions that evaluate two fractional solutions using only comparisons.
These new extensions are either unsolvable in polynomial time or require rounding with a large approximation factor to obtain a solution.
The authors also tried the extended multilinear extension~\cite{BF25}, but these attempts were unsuccessful; GPT recorded some key insights from these attempts, especially the small-block ideas stated in \cref{sec:overview-blocks}.
The authors finally returned to the multilinear extension, and GPT-6.2 found a way to guide continuous greedy using self-generated thresholds on Nov 21, 2026.
This led to a $(1-1/e-\varepsilon)$-approximation for monotone submodular maximization subject to a matroid constraint, with access to the comparison oracle.
The initial proof was considerably more complicated than the present version.
Through multiple rounds of understanding, verification, and simplification by the authors, we obtained the streamlined proof presented here and generalized the framework to arbitrary downward-closed polytopes with an approximate-linear oracle algorithm.
Besides GPT, Gemini also assisted with checking constants and edge cases, conducting literature checks, and preparing the manuscript.

\section*{Acknowledgments}
We thank Zhijie Zhang for helpful discussions.

%% file: 99-appendix.tex
\section{Parameters and Finite-Precision Implementation}
\label{app:impl}

Recall from \Cref{sec:overview-directions,sec:overview-ratio} that element prices bound the {\em average} progress along the feasible directions, so rounding each direction incurs only a small average price loss.
By contrast, altering even a single block in the reference set can affect all comparison scores, so we couple the ideal and finite-bit sampling procedures to produce identical sets throughout the run with high probability.

\subsection{Parameters and Error Estimates}
\label{app:params}

Let $0<\eps\le 1/8$ be rational and assume $n\ge 1$.
Set
\[
  K:=\left\lceil\frac{16384}{\eps}\right\rceil,\qquad
  \Delta:=\frac1K,\qquad
  \nu:=\frac{\Delta^5}{4},\qquad
  m:=\sum_{j=1}^{\min\{K,n\}}\binom{n}{j}.
\]
Let $L$ be the smallest power of two satisfying $L\ge 64m^2K^3$, and define $N:=L^2$ and $\eta:=1/(mL)$.
We use these full-ground-set parameters for every trial of \Cref{alg:list} (even when $U=\emptyset$), so $m$ always counts all blocks on $E$ and satisfies $m\ge n$.
Choosing $N$ to be a power of two allows equal-weight pairwise merges in \Cref{alg:matroid-round}.

With this choice of $\eta$, the deterministic regret terms of the probe and price updates in \Cref{lem:two-updates} sum to
\begin{align*}
  \frac{m+(K^2+12K)n}{2\eta N}+\frac{\eta}{2}\bigl(mK^2n^2+nm^2\bigr)
  &=\frac{m^2+(K^2+12K)mn+K^2n^2+nm}{2L}\\
  &\le\frac{9K^2m^2}{L}\le\frac{\Delta}{2},
\end{align*}
leaving a margin of $\Delta/2$ for dyadic direction rounding below.
Replacing sampled scores by their means incurs error at most $\Delta$ except with probability at most $m^2/N\le\eps/16$, leaving another $\eps/16$ for the coupling between ideal and finite-bit sampling.

Whenever $r_i>V/e$ for every $i$ in \Cref{prop:terminal}, summing the per-step Taylor error after dividing by $r_i$ contributes at most $en^2/(2N)\le 2\Delta$.
Combined with the errors from \Cref{lem:comp-ineq,lem:two-updates}, the total loss in the lower bound on $\log(V/r_N)$ is at most
\[
   3200\Delta+2\Delta+2\Delta=3204\Delta\le\eps/4.
\]
Finally, for \Cref{sec:inequality} we have $517\Delta<1/e$ and $1/K+(K+1)\nu\le 2\Delta$, and for $\beta=\eps/8\ge 2048\Delta$ in \Cref{sec:quantile} we have $2\Delta+2\nu/\beta^2\le 2\Delta+\Delta^3/2<\beta/2$.

\subsection{Dyadic Direction Rounding and Rational Arithmetic}
\label{app:arithmetic}

Because the prices passed to each oracle call depend on previously returned directions, we round each direction to a dyadic grid before using it in the trajectory step or the price update, preventing bit-length blowup.

Let $g=2^{-d}$ be the largest power of two satisfying $g\le\Delta/(2nK)$.
As in \Cref{prop:scaled-list}, let $\tilde{\bv}_i\in P$ be the direction returned by the additive oracle, taking $b=1$ when no scaling is needed, and form $\bv_i$ by rounding each coordinate of $b\tilde{\bv}_i$ down to the nearest multiple of $g$.
By down-closedness, $\bv_i\in bP$, and since every price lies in $[0,K]$,
\[
  \blambda_i\cdot(b\tilde{\bv}_i-\bv_i)\le nKg\le\Delta/2.
\]
In \Cref{lem:two-updates}, after scaling we have $A_U\bz+\bd=b\alpha\1_O$, so~\eqref{eq:relaxed-oracle} implies
\[
    \blambda_i\cdot(A_U\bz+\bd)
    \le b\blambda_i\cdot\tilde{\bv}_i
    \le \blambda_i\cdot\bv_i+\Delta/2,
\]
adding at most $\Delta/2$ to the right-hand side of~\eqref{eq:coupling-identity} in each round.
Averaging and using \Cref{app:params}, we still obtain~\eqref{eq:two-updates-bound} with total error at most $2\Delta$ under exact block sampling.
In \Cref{alg:matroid-round}, every returned direction is integral and is unaffected by rounding.

To bound intermediate bit lengths, let $D:=2^d\cdot K\cdot mL\cdot q_{\mathrm{scale}}$, where $q_{\mathrm{scale}}$ is the denominator of the update scaling factor ($\alpha$ or $b\alpha$).
We show by induction on $i$ that all coordinates of $\by_i$ and $\blambda_i$ are integer multiples of $D^{-i}$.
This holds trivially at $i=0$ since both vectors vanish.
Assuming it holds in round $i$, both $\eta A_U\by_i$ and $\eta A_U^\top\blambda_i$ are integer multiples of $D^{-(i+1)}$ because $A_U$ is integral and $\eta=1/(mL)$ is an integer multiple of $1/D$.
Because $D$ is the product of all four denominators, every remaining update term is already an integer multiple of $1/D$, and hence of $D^{-(i+1)}$: the scaled score term $\eta\alpha\widehat p_{i,T}$ or $\eta b\alpha\widehat p_{i,T}$ has denominator dividing $mL\cdot q_{\mathrm{scale}}\cdot K\mid D$, $\eta v_{i,e}$ has denominator dividing $mL\cdot 2^d\mid D$, and the scaled seed demand has denominator dividing $mL\cdot q_{\mathrm{scale}}\mid D$.
Box truncation preserves this grid because all box endpoints are integers.
Every probe and price vector therefore has coordinate bit length $O(N\log D+\log K)$, independently of the denominators returned by the additive oracle.

\subsection{Finite-Bit Comparison Sampling and Coupling}
\label{app:sampling}

Because every coordinate of $\bx_i$ is a multiple of $g/N$, sampling the background $B\sim R_{\bx_i}$ exactly requires only $d+\log_2 N$ fair bits per element, and the same holds for sampling from terminal points in \Cref{alg:quantile,alg:round-list}.

To sample the blocks added to $S$ and $R$, write $t=\Delta t_0$ and $s=\Delta s_0$ for independent $t_0,s_0\sim\Unif[0,1]$, and let $h=2^{-p}$ be the largest power of two satisfying $4mNh\le\eps/16$.
Round $t_0$ and $s_0$ down to multiples of $h$, compute the block activation probabilities from these rounded multipliers, and round each resulting probability down to a multiple of $h$ as well.
Every rounded uniform draw and Bernoulli trial then uses only $p=O(\log(Nm/\eps))$ fair bits.

Because this discretization slightly perturbs the conditional score means, consider a coupled ideal run that performs the exact same dyadic direction rounding but samples blocks using exact continuous probabilities as in \Cref{alg:cg}.
In this ideal run, $\bp_i$ equals the exact mean score vector for $f$ on $E$ in \Cref{alg:cg}, or for $f_C$ on $U$ in \Cref{alg:list}, so all invocations of \Cref{lem:comp-ineq} in \Cref{sec:fractional,sec:seeds} remain valid.

Couple the finite-bit and ideal runs by feeding identical oracle responses on identical queries and sharing the same independent uniform random numbers across corresponding draws.
Conditioned on all block choices agreeing prior to round $i$, the two runs share the same point, probe, prices, direction, and background in round $i$.
For each block $T$, rounding $t_0$ shifts its activation probability in $S$ by at most $\Delta y_{i,T}h\le h$, and rounding that probability shifts it by at most another $h$.
Comparing the shared uniform draw against both probabilities therefore produces different decisions with probability at most $2h$, and the same bound holds for $R$.
Across all at most $2m$ block decisions per round, whenever all decisions agree the two runs query identical sets and record identical scores even in the presence of ties.
By a union bound over all $N$ rounds, the two runs disagree with probability at most $4mNh\le\eps/16$.
Combined with \Cref{app:params}, this gives a total failure probability of at most $\eps/8$ for \Cref{prop:terminal} and for the designated trial in \Cref{lem:seed-residual,prop:scaled-list}, since the list guarantee requires only the single trial fixed by $O$ to succeed.

\Needspace{10\baselineskip}
\subsection{Query Complexity, Running Time, and Confidence}
\label{app:complexity}

There are $m\le(n+1)^K$ blocks and at most $(n+1)^{q+2}$ trials in \Cref{alg:list}, where $q=4K^6$.
Constructing $U$ uses at most $n$ comparisons per guess, and each of the $N$ rounds of a trial makes one additive-oracle query and at most $m+1$ comparisons, since all blocks share the initial comparison between $S$ and $R$.
Since $N=O(m^4K^6)$, a single run of \Cref{alg:list} uses at most
\[
    O\bigl((n+1)^{q+2}\bigl(n+N(m+1)\bigr)\bigr)
    =(n+1)^{O(1/\eps^6)}
\]
comparisons.
By \Cref{app:arithmetic,app:sampling}, the total number of arithmetic operations, random bits, and oracle input bit lengths are all polynomial in $n$ and the instance encoding length for fixed $\eps$, and by the running-time assumption on~\eqref{eq:additive-oracle}, the oracle calls also run in polynomial time.

For \Cref{thm:fractional} with target failure probability $\delta\in(0,1)$, given $k=\lceil\log_2(1/\delta)\rceil$, we replace $\delta$ by $2^{-k}\le\delta$ in \Cref{sec:seeds} and take the union of $k+1$ independent runs.
When $\alpha=1$, \Cref{alg:quantile} uses $O(MJ\log(2J))$ additional comparisons to sort $J$ samples for each of the $M$ candidates and select the best retained set.
Because $J=O(\eps^{-2}(k+\log(2M)))$ and $\lceil\log_2(4M\cdot 2^k)\rceil$ is computed directly by comparing integers against powers of two, the dependence on $\log(1/\delta)$ is polynomial.

For \Cref{thm:rounding,thm:matroid}, a single list suffices: we round each candidate in polynomial time and select the best resulting set using $|\cX_b|-1$ (or $|\cX|-1$) comparisons.
Throughout, the algorithms never evaluate $f$, $F$, or $V$, and if $V=f(\emptyset)$, every feasible output trivially meets the guarantee without needing to detect this degenerate case.